\documentclass{article} %
\usepackage{iclr2027_conference,times}

\usepackage{amsmath,amsfonts,bm}

\def\eqref#1{equation~\ref{#1}}

\def\1{\bm{1}}

\DeclareMathAlphabet{\mathsfit}{\encodingdefault}{\sfdefault}{m}{sl}
\SetMathAlphabet{\mathsfit}{bold}{\encodingdefault}{\sfdefault}{bx}{n}

\usepackage{hyperref}
\usepackage{url}
\usepackage{graphicx}
\usepackage{amsmath}
\usepackage{amssymb}
\usepackage{booktabs}
\usepackage[table]{xcolor}
\usepackage{enumitem}
\usepackage{multirow}
\usepackage{xspace}
\usepackage{algorithm}
\usepackage{algorithmic}

\newcommand{\majorrevision}[1]{\textcolor{black}{#1}}
\newenvironment{majorrevisiontable}
    {\color{black}\arrayrulecolor{black}}
    {\par\arrayrulecolor{black}}

\newcommand{\tool}{AnyEnhance2\xspace}
\newcommand{\headroom}{Headroom-Anchored RL\xspace}
\newcommand{\csg}{Condition-Swap Guidance\xspace}
\newcommand{\CSG}{CSG\xspace}

\title{\tool: Controlling Generative \\Freedom for Faithful and Universal\\ Audio Restoration}

\author{%
Junan Zhang$^{1}$, Chong Jing$^{1}$, Jing Yang$^{2}$, Yingda Shen$^{1}$ \\
\textbf{Yuancheng Wang$^{1}$, Fan Fan$^{2}$, Zhizheng Wu$^{1,3}$}\thanks{Corresponding author.} \\
$^{1}$The Chinese University of Hong Kong, Shenzhen \\
$^{2}$Institute of Media Technology and Experience Design, Huawei \\
$^{3}$Amphion Technology Co., Ltd. \\
\texttt{junanzhang@link.cuhk.edu.cn}, \texttt{wuzhizheng@cuhk.edu.cn}%
}

\iclrfinalcopy %
\begin{document}

\maketitle

\begin{abstract}
Universal audio restoration aims to recover speech, singing, and music from diverse and compounded degradations with a single model. Generative models suit this goal because they synthesize clean content rather than simply filtering the degraded input, but this creative freedom can also produce hallucinations: plausible-sounding output unsupported by the original signal, so controlling how far generation departs from the input is essential.
Two standard mechanisms govern this freedom: reward-based post-training refines the model toward perceptual quality targets, and inference-time guidance steers each sample toward the observed condition. As commonly implemented, each has a specific weakness that we address. Uniform reward optimization pushes every audio domain equally hard, so a domain that has saturated continues to receive noisy updates that degrade held-out quality; \headroom instead tracks each domain on its own and, once reward signals become unreliable, shifts that domain back toward a stable supervised target. Classifier-free guidance (CFG) steers away from a null reference that discards the degraded input, the very evidence that faithful restoration relies on; \csg (\CSG) replaces that null reference with a permuted copy of the input's own conditioning segments---same content, wrong timing---giving a structurally aware direction that improves perceptual quality and content accuracy together.
Combining both mechanisms, \tool, a single 500M flow-matching model, raises the mean opinion score of degraded inputs from 2.55 to 4.12 across six test sets and achieves the best spectral-fidelity and aesthetic scores among compared music systems. \CSG also transfers to a discrete-token speech enhancement model, showing it is not limited to diffusion guidance. Demo page: \url{https://anyenhance2.netlify.app}.
\end{abstract}

\section{Introduction}

Audio restoration has long been divided into specialized tasks, with distinct models developed for degradation types such as denoising~\citep{reddy2020interspeech,reddy2021icassp} and dereverberation~\citep{kinoshita2013reverb}, and for signal domains such as speech~\citep{zhao2022frcrn,richter2023sgmse,lemercier2023storm,fu2026rethinking}, singing voice~\citep{xu2023mbtfnet,jiang2025singverse}, and music~\citep{liu2026neural,kandpal2022musicenhancement,chae2023tfconformer,moliner2024babe2,melechovsky2025sonicmaster}. Generative modeling can bridge these divisions by changing the objective: instead of learning a deterministic map from a degraded signal to a clean one, a generative restorer learns the distribution of clean audio and resynthesizes a sample conditioned on the observation~\citep{li2024masksr,zhang2025anyenhance}. Its main advantage is the pre-established knowledge of the prior distribution of the clean data rather than simply filtering the degraded input. Therefore, a single generative model can handle complex, compound degradations and restore content that the original observation no longer carries.

This flexibility also creates a risk. The same capability that allows models to diverge from the input can produce hallucinations: content that sounds plausible but is not supported by the original source~\citep{wang2026reducing,rong2026stupase,rong2026pase,rong2026unipase,shen2027aurase}. The standard training objective lacks an explicit mechanism to ensure faithfulness, teaching the model to prioritize statistical likelihood over factual consistency with the input evidence. In speech, a model may change words and compromise content integrity; in music, it may alter melodies and violate artistic intent. Faithful restoration therefore requires controlling to avoid introducing hallucinations.

We argue that this loss of control appears at two stages where generative behavior is shaped: during post-training, where the model is refined toward quality targets via reward optimization, and during inference, where guidance steers each sample given the observed condition. \textbf{At the post-training stage,} to jointly optimize multiple domains such as speech and music, a single model is often trained with the same reinforcement learning (RL) objective and update strength across domains (e.g., direct preference optimization (DPO)~\citep{zhang2026multi}, FlowSE-GRPO~\citep{wang2026flowsegrpo}). However, we observe that the achievable gains from reward optimization yields uneven and asynchronous outcomes across domains~\citep{gao2023scaling}: speech quality may improve while music fidelity downgrades. The training process lacks a mechanism to recognize whether reward-driven updates can strike a balance across domains. \textbf{At inference,} classifier-free guidance (CFG)~\citep{ho2022classifier} steers conditional generation by extrapolating away from a null condition. Stronger guidance can initially improve faithfulness, but large extrapolation can reduce perceptual quality. At higher weights, both content accuracy and perceptual quality can degrade. This suggests that the negative reference itself, not only the guidance weight, matters.

Our solution to these two problems is to use signals already present within the system. (1) During post-training, for each domain, \textbf{\headroom} tracks whether the gap between top-scoring and mean rollout rewards~\citep{zheng2025diffusionnft} is closing. This trend indicates whether RL is still yielding genuine quality gains. When improvements stop, \headroom shifts the training objective from RL toward the supervised fine-tuning target. (2) At inference, we propose \textbf{\csg (\CSG)}. It replaces CFG's null reference with one formed by permuting conditioning chunks within the sample itself. The permuted condition shares the same content as the original but has wrong timing, so the guidance direction isolates the model's reliance on correct structural alignment. At the evaluated operating points, \CSG provides the best joint improvement in content accuracy and perceptual quality among the guidance methods we compare.

Combining these two mechanisms, we present \tool, a single 500M flow-matching~\citep{lipman2022flow} model that restores speech, singing voice, full-song mixtures, and instrumental music. \headroom stabilizes multi-domain post-training: over the same 1k--3k training interval, uniform RL degrades music log-spectral distance roughly 2.5$\times$ faster than \headroom, while \headroom keeps most of the speech gain. At inference, \CSG simultaneously improves naturalness and reduces word error rate on speech, and improves both spectral fidelity and perceptual quality on music. Across six test sets, \tool raises the mean opinion score of degraded inputs from 2.55 to 4.12 and attains the best Fr\'echet audio distance (FAD) and aesthetic scores among the compared music systems. \CSG also transfers without retraining to a discrete-token speech enhancement model~\citep{zhang2025anyenhance} and to the image restoration model DiffBIR~\citep{lin2024diffbir}. To summarize, our contributions are as follows:

\begin{itemize}[noitemsep,topsep=0pt]
    \item \headroom, a training-time controller that tracks reward headroom per domain and interpolates between RL and a supervised target accordingly.
    \item \csg, an inference-time guidance method that replaces the null negative reference with a misaligned condition constructed from the input sample.
    \item The \tool system, a single 500M model that restores speech, singing, full-song, and instrumental audio. Transfer experiments further show that \CSG generalizes to a discrete-token speech model and to image restoration.
\end{itemize}

\section{Related Work}
\label{sec:related}

\paragraph{Universal audio restoration.}
Audio restoration has moved from task-specific pipelines toward unified models that handle multiple distortions jointly.
VoiceFixer~\citep{liu2022voicefixer} was among the first, cascading a ResUNet-based Mel restorer with a GAN vocoder to deal with additive noise, reverberation, clipping, and bandwidth limitation. UNIVERSE~\citep{serra2022universe} and UNIVERSE++~\citep{scheibler2024universepp} extended the scope to codec artifacts and packet loss via score-based diffusion.
With the rise of generative modeling, architectures have diversified: MaskSR~\citep{li2024masksr} applies masked generative modeling to general speech restoration; AnyEnhance~\citep{zhang2025anyenhance} adds in-context-learning prompt guidance and semantic distillation~\citep{liu2024masksr2,yu2024representation}; LLaSE-G1~\citep{kang2025llase} uses a LLaMA backbone for multi-task enhancement; and inspired by zero-shot text-to-speech (TTS)~\citep{du2024cosyvoice2}, SenSE~\citep{li2025sense} autoregressively generates semantic tokens for flow-matching to synthesize the Mel spectrogram.
Alongside architecture advances, recent work addresses the distortion--perception tradeoff directly: UniPASE~\citep{rong2026unipase} introduces a distilled WavLM phonological prior~\citep{chen2022wavlm,rong2026pase} to reduce hallucinations in a cascaded restorer--upsampler pipeline, and RE-USE~\citep{fu2026rethinking} adopts a two-stage regression-then-GAN training guided by rate--distortion--perception theory.
In the music domain, SonicMaster~\citep{melechovsky2025sonicmaster} is the first unified generative model for music restoration and mastering, supporting text-conditioned or automatic modes.
The URGENT challenge series~\citep{zhang24h_interspeech,saijo2025urgent,li2026urgent} has further catalyzed the community by benchmarking universal speech enhancement across noise, reverb, bandwidth, and clipping conditions.
Despite this rapid progress, most systems still train with likelihood-based objectives that can misalign with human perception. When a single model serves multiple domains, this misalignment manifests unevenly---motivating the per-domain reward control we propose.

\paragraph{Reward-driven post-training for audio restoration.}
Post-training alignment via reinforcement learning from human feedback (RLHF)~\citep{ouyang2022training} and DPO~\citep{rafailov2023direct,zhang2026anyedit} is now standard for generative language and image models, and has recently entered audio restoration.
Proximal policy optimization (PPO)~\citep{schulman2017proximal} was first applied to a ratio-mask speech enhancer by perturbing the output mask to introduce stochasticity, optimizing toward mean-opinion-score (MOS) rewards~\citep{kumar2025using}.
DPO was then adopted with a single UTMOS~\citep{saeki2022utmos} reward~\citep{li2025aligning}.
Subsequent work moved to richer reward signals: multi-metric DPO jointly balances quality, fidelity, and speaker similarity~\citep{zhang2026multi}; FlowSE-GRPO~\citep{wang2026flowsegrpo} applied group relative policy optimization (GRPO)~\citep{shao2024deepseekmath}, which Flow-GRPO~\citep{liu2025flowgrpo} adapted to flow-matching models, with multiple rewards to a flow-matching enhancer; AuraSE~\citep{shen2027aurase} introduces inference policy optimization (IPO) to learn online from preferences across multi-configuration ODE decodings; and group sequence policy optimization (GSPO)~\citep{zheng2025gspo} was brought to speech-enhancement language models~\citep{berdoz2026post}.
In visual generation, DiffusionNFT~\citep{zheng2025diffusionnft} contrasts reward-positive and reward-negative generations on the forward process, providing a likelihood-free alternative to reverse-process RL.
All these methods apply \textbf{uniform} optimization pressure across domains; when a single model serves speech, singing, and music, each domain saturates at a different rate, and continued optimization past saturation degrades held-out quality~\citep{gao2023scaling}. \headroom detects this per-domain saturation and gates the learning signal accordingly.

\begin{figure}[t]
    \centering
    \includegraphics[width=\linewidth]{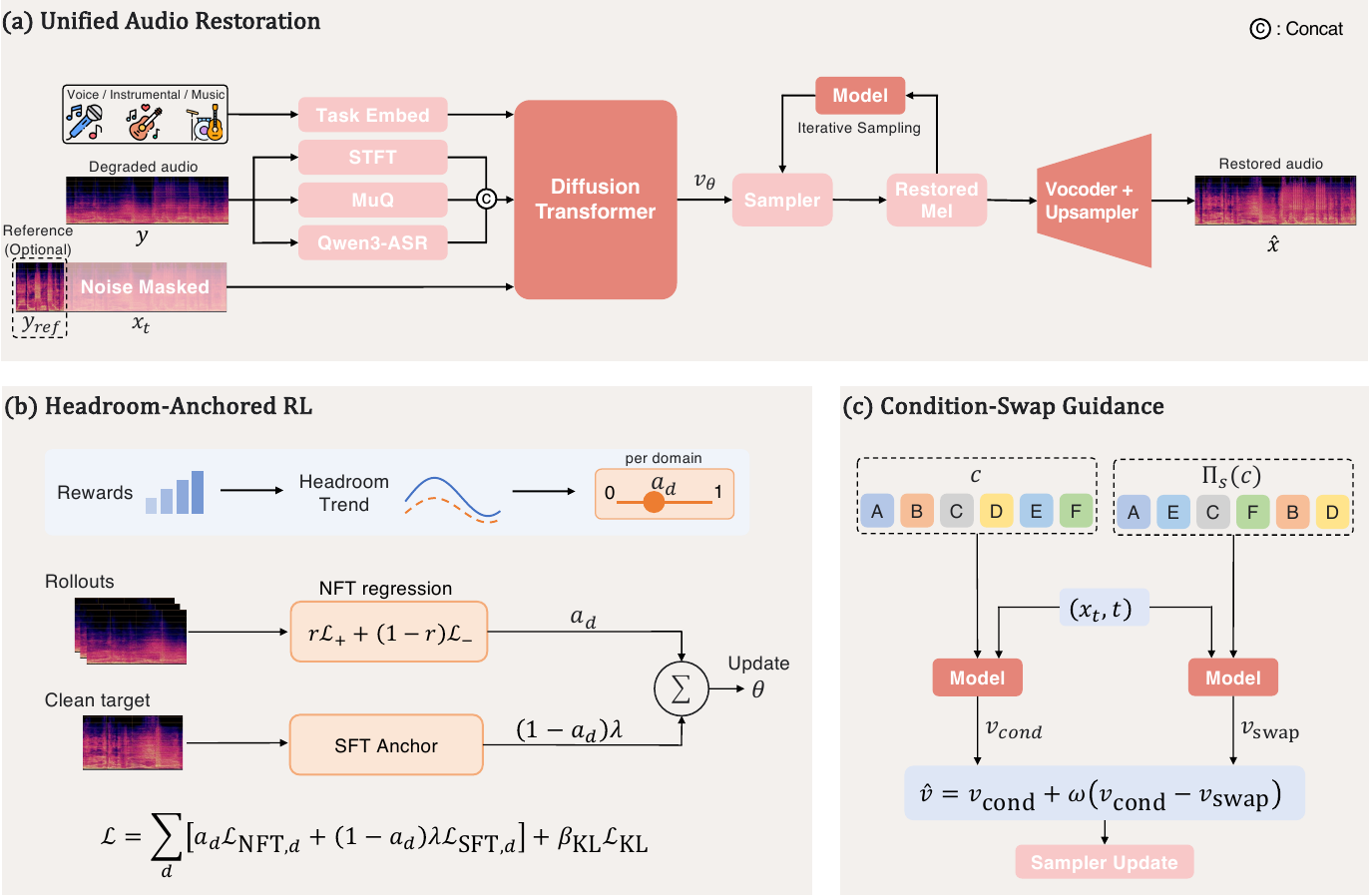}
    \caption{\tool overview. (a)~A single flow-matching model restores speech, singing, full-song, and instrumental audio, conditioned on three complementary streams extracted from the degraded input: Qwen3-ASR (speech semantics), MuQ (music semantics), and STFT (acoustic features). (b)~\headroom tracks per-domain reward headroom during post-training and gates between RL and a supervised anchor accordingly. (c)~\csg constructs a negative reference by permuting conditioning chunks within the sample, then steers sampling away from the temporally misaligned prediction.}
    \label{fig:method}
\end{figure}

\section{\tool for universal audio restoration}

\subsection{Preliminaries}
\label{sec:prelim}

\paragraph{Flow matching.}
Diffusion and flow models~\citep{lipman2022flow,liu2023flow} learn to reverse a forward noising process that interpolates between clean data $x_0$ and Gaussian noise $\epsilon\!\sim\!\mathcal{N}(0,I)$. Under the rectified-flow schedule $x_t = t\,x_0 + (1{-}t)\,\epsilon$, a velocity network $v_\theta(x_t,t,c)$ is trained to predict the tangent of the interpolation path, i.e.\ the target velocity $v = x_0 - \epsilon$. The training objective is
\begin{equation}
\mathcal{L}_{\mathrm{FM}} = \mathbb{E}_{t,\,x_0,\,\epsilon}\bigl[\,\lVert v_\theta(x_t,t,c) - (x_0 - \epsilon)\rVert^2\,\bigr], \label{eq:fm}
\end{equation}
and samples are generated by solving the ODE $\mathrm{d}x_t/\mathrm{d}t = v_\theta(x_t,t,c)$ from $t{=}0$ (noise) to $t{=}1$ (data).

\paragraph{Classifier-free guidance.}
To strengthen adherence to the condition $c$ at inference time, CFG~\citep{ho2022classifier} extrapolates between the conditional and an unconditional ($c{=}\varnothing$) prediction:
\begin{equation}
\hat{v} = v_\theta(x_t,t,c) + \omega\bigl(v_\theta(x_t,t,c) - v_\theta(x_t,t,\varnothing)\bigr), \label{eq:cfg}
\end{equation}
where $\omega$ controls the guidance strength.

\paragraph{DiffusionNFT.}
While policy-gradient methods such as GRPO discretize the reverse sampling process to apply RL, DiffusionNFT~\citep{zheng2025diffusionnft} operates directly on the forward process. For each prompt, $K$ samples are generated and scored by a reward function; the raw reward is normalized to an optimality probability $r\!\in\![0,1]$. A single model $v_\theta$ is then optimized via implicit positive and negative branches:
\begin{equation}
\mathcal{L}_{\mathrm{NFT}} = \mathbb{E}\bigl[\,r\,\lVert v_\theta^{+} - v\rVert^2 + (1-r)\,\lVert v_\theta^{-} - v\rVert^2\,\bigr], \label{eq:nft}
\end{equation}
where $v_\theta^{+}\!=\!(1{-}\beta)\,v^{\mathrm{old}}\!+\!\beta\,v_\theta$ and $v_\theta^{-}\!=\!(1{+}\beta)\,v^{\mathrm{old}}\!-\!\beta\,v_\theta$. The positive branch drives the policy toward high-reward samples while the negative branch steers it away from low-reward ones, defining an implicit improvement direction without requiring likelihood estimation.

\subsection{System Overview}

\tool is a Diffusion Transformer~\citep{peebles2023scalable} (DiT) that restores speech, singing voice, full-song mixtures, and instrumental music with a single set of weights. The model operates on Mel spectrograms: $x_0$ is the clean target and the condition $c$ concatenates three streams extracted from the degraded input $y$---Qwen3-ASR~\citep{shi2026qwen3} (speech semantics), MuQ~\citep{zhu2025muq} (music semantics), and power-compressed STFT (acoustic features)---both semantic encoders being stabilized via representation distillation~\citep{rong2026pase,rong2026unipase} (Figure~\ref{fig:method}a). Optionally, a clean reference clip $y_\mathrm{ref}$ is concatenated as an in-context prompt to better preserve speaker identity or timbral characteristics (Appendix Tables~\ref{tab:prompt_speech} and~\ref{tab:prompt_music}). The restored Mel $\hat{x}_0$ is converted to 24\,kHz audio by a Vocos vocoder~\citep{siuzdak2023vocos}; for listening, a second Vocos model~\citep{sharma2026vocosbwe} extends it to 48\,kHz. Training proceeds in three stages: flow-matching pre-training ($\mathcal{L}_{\mathrm{FM}}$), supervised fine-tuning on quality-filtered data, and DiffusionNFT post-training. The latter two stages introduce \headroom (\S\ref{sec:headroom}) and \csg (\S\ref{sec:csg}), described next. Further implementation details are in Appendix~\ref{sec:appendix_implementation}.

\subsection{Headroom-Anchored Reinforcement Learning}
\label{sec:headroom}

\begin{algorithm}[t]
\caption{Headroom-Anchored RL (one iteration)}\label{alg:headroom}
\small
\begin{algorithmic}[1]
\REQUIRE Policy $\theta$, reference $\theta_\mathrm{ref}$; per-domain EMA state; $\tau$, $q$, $\beta_f$, $\beta_s$, $\lambda$, $\beta_\mathrm{KL}$
\STATE Roll out $K$ samples per prompt with $\theta_\mathrm{old}$; decode to waveforms
\STATE Score with domain-routed reward; per-key group-normalize; combine and per-domain renormalize $\to$ implicit target $r$
\FOR{each domain $d$}
  \STATE $g_d \gets \overline{R}_d^{\,(q)} - \mathrm{mean}(R_d)$ \hfill $\triangleright$ top-$q$ fraction vs.\ mean gap
  \STATE $\mathrm{fast} \gets \mathrm{EMA}_{\beta_f}(g_d)$, \; $\mathrm{slow} \gets \mathrm{EMA}_{\beta_s}(g_d)$
  \STATE $z \gets (\mathrm{fast} - \mathrm{slow}) \,/\, \mathrm{scale}_d$ \hfill $\triangleright$ self-normalized slope
  \STATE $a_d \gets \mathrm{clip}(\sigma(-z/\tau),\; a_{\min},\; 1)$ \hfill $\triangleright$ gap closing $\Rightarrow$ $a_d \to 1$
  \IF{warmup}
    \STATE $a_d \gets 1$
  \ENDIF
\ENDFOR
\STATE $\mathcal{L} \gets \sum_d \bigl[a_d\,\mathcal{L}_{\mathrm{NFT},d}(r) + (1-a_d)\,\lambda\,\mathcal{L}_{\mathrm{SFT},d}\bigr] + \beta_\mathrm{KL}\,\mathrm{KL}(\theta\|\theta_\mathrm{ref})$
\STATE Update $\theta$ with $\nabla_\theta \mathcal{L}$
\end{algorithmic}
\end{algorithm}

Applying DiffusionNFT with domain-specific composite rewards uniformly across domains exposes reward over-optimization: the training reward becomes unstable and held-out fidelity degrades, even though the RL objective itself does not signal a problem (Figure~\ref{fig:headroom}a vs.\ b). This degradation is domain-dependent---music fidelity deteriorates long before speech quality does---because each domain saturates its reward at a different rate. A natural remedy is to mix RL with supervised fine-tuning so that the data distribution anchors the policy when reward signals become unreliable~\citep{ouyang2022training,chen2026wavalign,ma2025relift}; \majorrevision{unlike fixed-weight anchoring~\citep{ouyang2022training} or variance-based gates for early rollouts~\citep{chen2026wavalign},} the remaining question is \textbf{when} and \textbf{how much} to shift.

We detect this saturation by tracking the \textbf{reward headroom}, defined as the gap between the top-$q$ fraction mean and the batch mean of the reward vector $R_d$ within each domain $d$:
\begin{equation}
g_d = \overline{R}_d^{\,(q)} - \mathrm{mean}(R_d), \label{eq:gap}
\end{equation}
where $\overline{R}_d^{\,(q)}$ averages the highest $q$-fraction of scores in the batch.
A narrowing gap means the policy mean is catching up with the best rollouts---the high-reward behavior is reproducible and RL should continue. A widening gap, by contrast, indicates that top-scoring samples are pulling away from the mean without the mean following: these outliers likely exploit weaknesses in the reward model rather than representing genuine quality gains. We monitor this trend via a fast--slow exponential moving average (EMA) pair:
\begin{equation}
\mathrm{slope}_d = \mathrm{EMA}_{\beta_\mathrm{fast}}(g_d) - \mathrm{EMA}_{\beta_\mathrm{slow}}(g_d), \label{eq:slope}
\end{equation}
and convert the self-normalized slope into a per-domain gate:
\begin{equation}
a_d = \mathrm{clip}\!\left(\sigma\!\left(\frac{-\,\mathrm{slope}_d}{\mathrm{scale}_d \cdot \tau}\right),\; a_{\min},\; 1\right), \label{eq:gate}
\end{equation}
where $\mathrm{scale}_d = \mathrm{EMA}_{\beta_\mathrm{fast}}(\lvert\mathrm{slope}_d\rvert)$ is the running mean magnitude of the slope, which makes the gate invariant to the reward scale of each domain, and $\tau$ controls how sharply the gate responds. The per-domain loss interpolates between DiffusionNFT and a supervised anchor:
\begin{equation}
\mathcal{L} = \textstyle\sum_d \bigl[\,a_d\,\mathcal{L}_{\mathrm{NFT},d} + (1 - a_d)\,\lambda\,\mathcal{L}_{\mathrm{SFT},d}\,\bigr] + \beta_{\mathrm{KL}}\,\mathcal{L}_{\mathrm{KL}}, \label{eq:headroom_loss}
\end{equation}
where $\mathcal{L}_{\mathrm{SFT},d}$ is the flow-matching loss on clean targets. When $a_d$ is high, the domain trains via RL; when headroom is exhausted and $a_d$ drops, the SFT term anchors the model to the data distribution, preventing the drift that unchecked RL would cause. Setting $a_d{\equiv}1$ recovers Fully-RL; $a_d{\equiv}0$ recovers continued SFT. Algorithm~\ref{alg:headroom} summarizes one training iteration.

\subsection{Condition-Swap Guidance}
\label{sec:csg}

In audio restoration, the condition $c$ is the degraded input itself---it carries the content evidence the model must preserve. CFG (Eq.~\ref{eq:cfg}) steers generation away from a negative reference ( like a null condition $\varnothing$ that discards this evidence entirely). In text-to-image generation, where $\varnothing$ simply means ``no text prompt,'' this is a reasonable unconditional baseline; in restoration, it removes the very signal that defines faithfulness, which means the negative reference needs a more suitable substitute in this case. In practical, the useful guidance range is consequently narrow and modest strengths help, but stronger extrapolation away from $\varnothing$ degrades both perceptual quality and content accuracy.

\CSG replaces $\varnothing$ with a permuted copy $\tilde{c} = \Pi_S(c)$ of the sample's own condition:
\begin{equation}
\hat{v} = v_\theta(x_t, t, c) + \omega\bigl(v_\theta(x_t, t, c) - v_\theta(x_t, t, \tilde{c})\bigr), \label{eq:csg}
\end{equation}
where $\omega$ controls guidance strength. To construct $\tilde{c}$, we partition $c$ into temporal chunks and permute dissimilar segments so that each chunk lands in a mismatched position (Figure~\ref{fig:method}c). The resulting $\tilde{c}$ keeps the content of $c$ but has the wrong timing. The guidance direction $v_\theta(\cdot, c) - v_\theta(\cdot, \tilde{c})$ therefore isolates the model's reliance on correct structural alignment; extrapolating along it pushes the sample toward stronger consistency with the input.

Negative prompting in text-to-image generation~\citep{liu2022composable,ban2024negative} also replaces $\varnothing$ with another condition, but that condition must be defined by hand as a description of what to avoid. \CSG needs no such definition: its negative reference is constructed from the sample's own condition, keeping the content and breaking only the alignment. \majorrevision{Dynamic guidance~\citep{papalampidi2026dynamic,triaridis2025dynamic} relies on external evaluators, while EMAG~\citep{yadav2026emag} and} Self-Swap Guidance (SSG)~\citep{zhang2026ssg} \majorrevision{perturb internal attention or hidden states}; \CSG instead permutes the condition once per input, before it enters the network, and yields larger gains (Table~\ref{tab:guidance_speech}). Because the negative reference comes from the input itself, the same rule applies unchanged to discrete tokens and VAE latents (\S\ref{sec:transfer}), for which a negative condition would be hard to specify by hand; the swap recipe and hyperparameters are in Appendices~\ref{sec:appendix_csg} and~\ref{sec:appendix_implementation}.

\begin{table}[t]
\centering
\caption{Speech and singing restoration. \tool is a single 500M non-autoregressive model covering four audio domains; all other systems except AnyEnhance are speech-only. \textbf{Bold}/\underline{underline}: best/second-best per column. On speech, speech-only systems (SenSE, RE-USE) lead most perceptual columns; \tool remains competitive as the only multi-domain model. On singing, \tool leads four of six columns.}
\label{tab:main_speech}
\small
\setlength{\tabcolsep}{6pt}
\renewcommand{\arraystretch}{0.95}
\begin{tabular}{lcccccc}
\toprule
\textbf{Model} & \textbf{SIG$\uparrow$} & \textbf{BAK$\uparrow$} & \textbf{OVRL$\uparrow$} & \textbf{NISQA$\uparrow$} & \textbf{SBS$\uparrow$} & \textbf{SIM$\uparrow$} \\
\midrule
\rowcolor{gray!20}\multicolumn{7}{c}{\textbf{LibriVox-GSR}\ \ (speech)} \\
\midrule
VoiceFixer & 3.365 & 3.971 & 3.085 & 3.770 & 0.706 & 0.864 \\
AnyEnhance & 3.546 & 4.142 & 3.308 & 4.346 & 0.822 & 0.955 \\
LLaSE-G1   & 3.456 & 4.034 & 3.159 & 3.834 & 0.711 & 0.890 \\
PASE       & 3.359 & 3.985 & 3.068 & 3.656 & 0.838 & 0.944 \\
UniPASE    & 3.553 & 4.101 & 3.298 & 4.259 & \textbf{0.862} & \textbf{0.959} \\
UniSE      & \textbf{3.608} & 4.091 & 3.339 & 3.933 & 0.747 & 0.911 \\
SenSE      & 3.587 & \textbf{4.175} & \textbf{3.375} & \textbf{4.719} & 0.840 & \underline{0.957} \\
RE-USE     & \underline{3.596} & \underline{4.174} & \textbf{3.375} & 4.485 & \underline{0.842} & 0.952 \\
\cmidrule{1-7}
\tool      & 3.594 & 4.170 & 3.353 & \underline{4.590} & 0.800 & 0.941 \\
\midrule
\rowcolor{gray!20}\multicolumn{7}{c}{\textbf{CCMusic-GSR}\ \ (singing)} \\
\midrule
VoiceFixer & 2.750 & 3.094 & 2.354 & 2.917 & 0.636 & 0.823 \\
AnyEnhance & 3.235 & 3.542 & 2.790 & 3.327 & \textbf{0.811} & \textbf{0.914} \\
LLaSE-G1   & 2.983 & 3.606 & 2.589 & 3.111 & 0.627 & 0.820 \\
PASE       & 3.047 & 3.559 & 2.642 & 3.451 & 0.712 & 0.874 \\
UniPASE    & 3.184 & 3.516 & 2.733 & 3.304 & \underline{0.756} & 0.888 \\
UniSE      & 3.130 & 3.431 & 2.718 & 3.628 & 0.726 & 0.852 \\
SenSE      & 3.272 & 3.651 & 2.871 & 3.753 & 0.734 & 0.855 \\
RE-USE     & \underline{3.324} & \textbf{3.840} & \underline{2.956} & \underline{3.793} & 0.794 & \underline{0.911} \\
\cmidrule{1-7}
\tool      & \textbf{3.350} & \underline{3.816} & \textbf{2.978} & \textbf{4.317} & \textbf{0.811} & 0.909 \\
\bottomrule
\end{tabular}
\end{table}

\begin{table}[t]
\centering
\caption{Music restoration on MUSDB18, whole-utterance inference. \tool uses MuQ-only \CSG at $\omega=0.5$. \textbf{Bold}/\underline{underline}: best/second-best per column. Degraded input and clean reference are shown for scale and excluded from ranking.}
\label{tab:main_music}
\small
\setlength{\tabcolsep}{6pt}
\renewcommand{\arraystretch}{0.95}
\begin{tabular}{lcccccc}
\toprule
\textbf{Model} & \textbf{FAD$\downarrow$} & \textbf{LSD$\downarrow$} & \textbf{SSIM$\uparrow$} & \textbf{PQ$\uparrow$} & \textbf{CE$\uparrow$} & \textbf{CU$\uparrow$} \\
\midrule
\rowcolor{gray!20}\multicolumn{7}{c}{\textbf{MUSDB18} (full song)} \\
\midrule
Degraded input       & 0.159 & 9.862 & 0.679 & 5.679 & 5.394 & 5.424 \\
Clean reference      & -- & -- & -- & 7.323 & 6.863 & 7.155 \\
\cmidrule{1-7}
Mel2Mel $+$ DiffWave & 0.514 & 18.852 & 0.416 & 5.794 & 5.452 & 5.640 \\
TF-Conformer         & 0.134 & 12.182 & \underline{0.638} & 6.461 & 6.193 & 6.262 \\
SonicMaster          & 0.181 & 9.714 & 0.537 & 6.121 & 5.947 & 5.804 \\
MaskSR               & \underline{0.104} & \underline{7.833} & 0.619 & 6.631 & 6.343 & 6.306 \\
AnyEnhance (MERT)    & 0.112 & 8.371 & 0.624 & \underline{6.783} & \underline{6.372} & \underline{6.505} \\
\cmidrule{1-7}
\tool                & \textbf{0.084} & \textbf{6.963} & \textbf{0.682} & \textbf{7.335} & \textbf{6.975} & \textbf{7.165} \\
\midrule
\rowcolor{gray!20}\multicolumn{7}{c}{\textbf{MUSDB18} (instrumental)} \\
\midrule
Degraded input       & 0.154 & 9.928 & 0.671 & 5.988 & 5.634 & 6.068 \\
Clean reference      & -- & -- & -- & 7.335 & 6.940 & 7.490 \\
\cmidrule{1-7}
Mel2Mel $+$ DiffWave & 0.422 & 16.999 & 0.431 & 6.238 & 5.889 & 6.341 \\
TF-Conformer         & 0.121 & 11.517 & \underline{0.635} & 6.789 & 6.414 & 6.861 \\
SonicMaster          & 0.145 & 9.767 & 0.542 & 6.541 & 6.266 & 6.586 \\
MaskSR               & \underline{0.069} & \underline{7.982} & 0.628 & 6.972 & 6.608 & 7.053 \\
AnyEnhance (MERT)    & 0.079 & 8.371 & 0.624 & \underline{7.118} & \underline{6.675} & \underline{7.230} \\
\cmidrule{1-7}
\tool                & \textbf{0.041} & \textbf{6.890} & \textbf{0.683} & \textbf{7.519} & \textbf{7.217} & \textbf{7.638} \\
\bottomrule
\end{tabular}
\end{table}

\section{Experiments}
\label{sec:exp}

\subsection{Setup}

\paragraph{Data and evaluation.}
Training data comprises speech and singing voice from the AnyEnhance pipeline~\citep{zhang2025anyenhance} augmented with UniPASE-style degradations~\citep{rong2026unipase}, plus 6{,}857 hours of music from SingNet~\citep{gu2025singnet} with a degradation pipeline following SonicMaster~\citep{melechovsky2025sonicmaster} with environmental noise augmentation. We evaluate on four held-out test sets: LibriVox-GSR~\citep{kearns2014librivox} (speech, 500 utterances), CCMusic-GSR~\citep{ccmusic} (singing, 500 utterances), and MUSDB18~\citep{rafii2017musdb18} full-song and instrumental (music, 500 each). A listening test with 12 participants covers six sets: real speech, singing, instrumental, and full-song recordings, plus the two simulated MUSDB18 sets (Table~\ref{tab:mos}).

For speech and singing, we report DNSMOS~\citep{reddy2022dnsmos} SIG/BAK/OVRL, NISQA~\citep{mittag2021nisqa}, SpeechBERTScore~\citep{saeki2024speechbertscore} (SBS), and speaker similarity (SIM). For music, we report log-spectral distance (LSD), Mel-SSIM, FAD~\citep{kilgour2019fad}, and Audiobox Aesthetics~\citep{tjandra2025audioboxaes} PQ/CE/CU. In the guidance ablation (Table~\ref{tab:guidance_speech}), we additionally compute WER via Whisper~\citep{radford2023whisper} to directly measure content-level hallucination. Full definitions are in Appendix~\ref{sec:appendix_evaluation}.

\paragraph{Models and baselines.}
\tool is a single 500M-parameter DiT trained in three stages: (1)~flow-matching pre-training on the full data mixture for 300k steps, (2)~supervised fine-tuning (SFT) on quality-filtered data for 50k steps, and (3)~DiffusionNFT post-training with \headroom for 1k steps (see Appendix~\ref{sec:appendix_implementation} for full architecture and training details). The deployed checkpoint (Headroom-1k) uses \CSG at inference ($\omega{=}1.0$ for speech/singing, $\omega{=}0.5$ MuQ-only for music)\majorrevision{, selected on a 400-clip validation split}. We compare against eight speech systems---VoiceFixer~\citep{liu2022voicefixer}, AnyEnhance~\citep{zhang2025anyenhance}, LLaSE-G1~\citep{kang2025llase}, PASE~\citep{rong2026pase}, UniPASE~\citep{rong2026unipase}, UniSE~\citep{yan2025unise}, SenSE~\citep{li2025sense}, and RE-USE~\citep{fu2026rethinking}---and five music systems---Mel2Mel$+$DiffWave~\citep{kandpal2022musicenhancement}, TF-Conformer~\citep{chae2023tfconformer}, SonicMaster~\citep{melechovsky2025sonicmaster}, MaskSR~\citep{li2024masksr}, and AnyEnhance (MERT~\citep{li2024mert}). The last two music baselines are retrained on the same SingNet data as \tool for a fair comparison. Baseline descriptions \majorrevision{and parameter counts} are in Appendix~\ref{sec:appendix_baselines}. 

\subsection{Main results}

A single \tool model is the best system on music, the best or near-best on singing, and competitive with speech-only specialists on speech (Tables~\ref{tab:main_speech} and~\ref{tab:main_music}). On both MUSDB18 subsets, \tool leads all six music metrics; its FAD is 19\% lower than that of the next-best system, MaskSR, on full songs (0.084 vs.\ 0.104) and 41\% lower on instrumental tracks (0.041 vs.\ 0.069). It is also the only system whose Mel-SSIM does not fall below that of the degraded input, and its aesthetic scores exceed those of the clean reference; because its LSD and FAD are also the best, these aesthetic gains do not come from trading away fidelity. On singing, where the speech-only baselines operate outside their training domain, \tool leads SIG, OVRL, and NISQA (4.317 vs.\ 3.793 for RE-USE, the next best) and is within 0.03 of the best system on BAK, SBS, and SIM. Speech is the most competitive domain: speech-only specialists hold the best score in every column. \tool ranks second or third on all four perceptual metrics, including second on NISQA (4.590 vs.\ 4.719 for SenSE), but trails the best system, UniPASE, on SBS (0.800 vs.\ 0.862) and SIM (0.941 vs.\ 0.959); a 3\,s speaker prompt raises SIM to 0.953 (Appendix Table~\ref{tab:prompt_speech}).

In the listening test (Table~\ref{tab:mos}), twelve listeners rated the degraded input, AnyEnhance, and \tool on a 1--5 scale across six test sets, with the music variant AnyEnhance (MERT) used on the four music sets. \tool raises the overall mean opinion score from 2.55 to 4.12 ($+$1.57) and scores \majorrevision{significantly} higher than AnyEnhance on every set \majorrevision{($p \le 1.9\times 10^{-3}$)}. Gains are largest on voice ($+$2.37 averaged over speech and singing), followed by instrumental ($+$1.25) and full-song music ($+$1.09).

\begin{figure}[t]
  \centering
  \includegraphics[width=\linewidth]{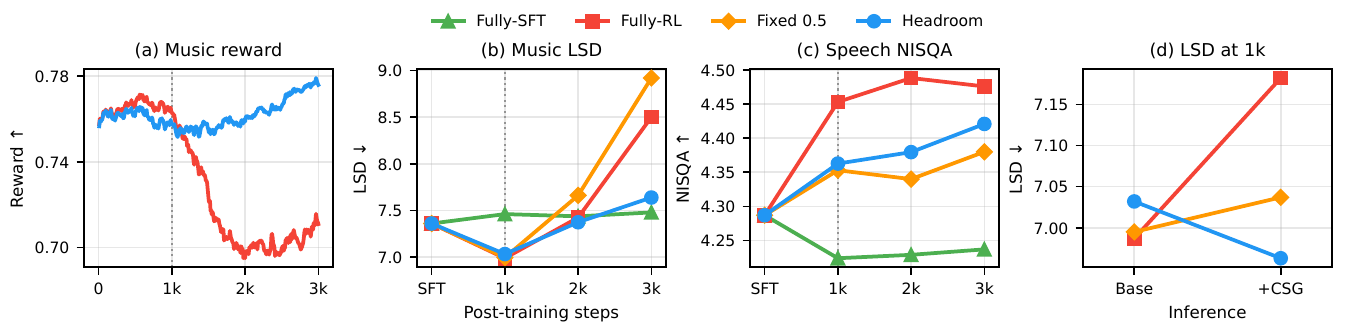}
  \vspace{-20pt}
  \caption{Headroom versus constant-gate schedules, all starting from SFT-50k; Fully-SFT, Fully-RL, and Fixed 0.5 hold the gate at $a_d{=}0$, $1$, and $0.5$. (a)~Music training reward (moving average over $\pm$320 steps). (b,\,c)~Held-out music LSD and speech NISQA without guidance. (d)~Music LSD at the 1k checkpoint before and after adding \CSG. Dotted lines mark the deployed 1k checkpoint.}
  \label{fig:headroom}
\end{figure}

\subsection{Ablation on Headroom training stability}
\label{sec:exp_headroom}

Figure~\ref{fig:headroom} compares Headroom with three constant-gate schedules from the same SFT-50k initialization: continued SFT ($a_d{\equiv}0$), Fully-RL ($a_d{\equiv}1$), and a fixed mixture ($a_d{\equiv}0.5$). Under Fully-RL, the music training reward falls from 0.76 at 1k to 0.70 at 2k, while Headroom's stays between 0.75 and 0.78 (panel~a). Held-out fidelity follows the reward: from 1k to 3k, Fully-RL's LSD rises by 1.51 (6.987$\to$8.501; panel~b), about $2.5\times$ Headroom's rise (7.032$\to$7.639), and its FAD rises by 0.056 versus 0.011. The fixed mixture does not prevent this drift; its LSD reaches 8.921 at 3k. On speech (panel~c), every schedule that uses RL improves NISQA while continued SFT does not, and Headroom keeps about 70\% of Fully-RL's gain at 3k.

Without guidance, Fully-RL-1k is slightly ahead of Headroom-1k (NISQA 4.453 vs.\ 4.363, LSD 6.987 vs.\ 7.032), but the two respond differently to \CSG (panel~d): Headroom's music LSD improves (7.032$\to$6.963) while Fully-RL's worsens (6.987$\to$7.182), and Headroom-1k with \CSG also has the lowest FAD (0.084 vs.\ 0.090), at a cost of 0.05 NISQA. We therefore deploy Headroom-1k: it gives the best music fidelity at the deployed operating point and drifts far more slowly if training continues. Appendix~\ref{sec:appendix_headroom} gives the full results, including gate trajectories showing that the controller closes the music gate right after warm-up while keeping speech RL open (by 1k, the running mean of $a_d$ is 0.35 for music and 0.96 for speech).

\subsection{Ablation on Condition-Swap Guidance}
\label{sec:exp_csg}

\paragraph{Guidance comparison.}
As shown in Table~\ref{tab:guidance_speech}, we compare \CSG with CFG and \majorrevision{six} other guidance methods that need no null condition: SSG~\citep{zhang2026ssg}, \majorrevision{EMAG~\citep{yadav2026emag},} PAG~\citep{ahn2024pag}, SEG~\citep{hong2024seg}, SAG~\citep{hong2023sag}, and autoguidance~\citep{karras2024guiding}, all using Headroom-1k weights; Appendix~\ref{sec:appendix_guidance_music} describes each method and its settings. On speech, \CSG has both the best NISQA (4.590) and the best WER (0.2244). \majorrevision{EMAG and} SAG raise WER above the unguided baseline (\majorrevision{0.2578 and} 0.2672 vs.\ 0.2516), indicating that blurred attention maps can harm content fidelity\majorrevision{; Appendix~\ref{sec:appendix_wer} decomposes the WER errors}. On music (Appendix Table~\ref{tab:guidance_music}), \CSG is best on LSD, PQ, CE, and CU; only \majorrevision{EMAG and} SAG \majorrevision{have} a lower FAD.

\paragraph{Further ablations.}
The condition-stream ablation (Appendix~\ref{sec:appendix_stream}) confirms the domain recipe: speech benefits from swapping all three streams; music must preserve the STFT anchor and swap only MuQ. Appendix~\ref{sec:appendix_swap} further ablates the swap ratio, pairing policy, and guidance window.

\paragraph{Transfer to other models.}\label{sec:transfer}
On AnyEnhance~\citep{zhang2025anyenhance}, a discrete masked-token speech enhancement model, \CSG reduces WER from 0.207 to 0.188 and raises SBS from 0.821 to 0.829 (Appendix Table~\ref{tab:transfer_discrete}); on DiffBIR~\citep{lin2024diffbir}, an image restoration model, it improves SSIM~\citep{wang2004ssim}, LPIPS~\citep{zhang2018lpips}, DISTS~\citep{ding2022dists}, and NIQE~\citep{mittal2013niqe} on three benchmarks (Appendix Table~\ref{tab:diffbir}).

\begin{table}[t]
\centering
\caption{Guidance mechanisms compared on LibriVox speech, all using Headroom-1k weights at one strength each; the noisy input has a WER of 0.2109. \textbf{Bold}/\underline{underline}: best/second-best per column.}
\label{tab:guidance_speech}
\small
\setlength{\tabcolsep}{4pt}
\renewcommand{\arraystretch}{0.95}
\begin{tabular}{lccccccc}
\toprule
\textbf{Method} & \textbf{SIG$\uparrow$} & \textbf{BAK$\uparrow$} & \textbf{OVRL$\uparrow$} & \textbf{NISQA$\uparrow$} & \textbf{SBS$\uparrow$} & \textbf{SIM$\uparrow$} & \textbf{WER$\downarrow$} \\
\midrule
Base                          & 3.593 & 4.162 & 3.339 & 4.363 & 0.789 & 0.934 & 0.2516 \\
CFG 1.5                       & 3.569 & 4.163 & 3.321 & \underline{4.460} & \textbf{0.805} & \textbf{0.943} & \underline{0.2324} \\
SSG-token 0.5                 & 3.594 & 4.166 & 3.344 & 4.405 & 0.789 & 0.934 & 0.2396 \\
\majorrevision{EMAG 1.5} & \majorrevision{3.595} & \majorrevision{4.162} & \majorrevision{3.340} & \majorrevision{4.401} & \majorrevision{0.783} & \majorrevision{0.933} & \majorrevision{0.2578} \\
PAG 0.5                       & \textbf{3.604} & 4.165 & 3.350 & 4.369 & 0.796 & 0.935 & 0.2398 \\
SEG 2.0, $\sigma=8$           & \underline{3.602} & 4.169 & \underline{3.352} & 4.457 & 0.789 & 0.935 & 0.2490 \\
SAG 0.75, $\sigma=1$, $k=9$   & 3.601 & \textbf{4.171} & \textbf{3.353} & 4.404 & 0.788 & 0.934 & 0.2672 \\
Autoguidance 0.5              & 3.596 & 4.169 & 3.346 & 4.397 & 0.789 & 0.934 & 0.2495 \\
\CSG 1.0                      & 3.594 & \underline{4.170} & \textbf{3.353} & \textbf{4.590} & \underline{0.800} & \underline{0.941} & \textbf{0.2244} \\
\bottomrule
\end{tabular}
\end{table}

\begin{table}[t]
\centering
\caption{Subjective MOS evaluation (12 listeners, 1--5 scale\majorrevision{, mean $\pm$ 95\% CI; paired $t$-test $p$-values vs.\ AnyEnhance}). \tool raises the overall mean MOS from 2.55 to 4.12 ($+$1.57) and exceeds the AnyEnhance baseline on all six test sets.}
\label{tab:mos}
\small
\setlength{\tabcolsep}{3pt}
\renewcommand{\arraystretch}{0.95}
\begin{tabular}{llcccc}
\toprule
\textbf{Category} & \textbf{Test set} & \textbf{Degraded} & \textbf{AnyEnhance} & \textbf{\tool} & \majorrevision{\textbf{$\Delta$ vs.\ AE ($p$-value)}} \\
\midrule
\multirow{2}{*}{Voice}
  & Singing (10) & 2.325\,\majorrevision{$\pm$\,0.142} & 4.075\,\majorrevision{$\pm$\,0.118} & \textbf{4.537}\,\majorrevision{$\pm$\,0.086} & \majorrevision{$+$0.462 ($6.0{\times}10^{-10}$)} \\
  & Speech (10) & 1.975\,\majorrevision{$\pm$\,0.136} & 4.275\,\majorrevision{$\pm$\,0.107} & \textbf{4.500}\,\majorrevision{$\pm$\,0.092} & \majorrevision{$+$0.225 ($1.9{\times}10^{-3}$)} \\
\midrule
\multirow{2}{*}{Instrumental}
  & MUSDB18-Instr.\ (10) & 2.500\,\majorrevision{$\pm$\,0.198} & 3.300\,\majorrevision{$\pm$\,0.187} & \textbf{4.220}\,\majorrevision{$\pm$\,0.135} & \majorrevision{$+$0.920 ($7.9{\times}10^{-11}$)} \\
  & Real music (10) & 2.974\,\majorrevision{$\pm$\,0.145} & 3.171\,\majorrevision{$\pm$\,0.166} & \textbf{3.750}\,\majorrevision{$\pm$\,0.146} & \majorrevision{$+$0.579 ($5.4{\times}10^{-7}$)} \\
\midrule
\multirow{2}{*}{Full song}
  & MUSDB18-Full (10) & 2.525\,\majorrevision{$\pm$\,0.187} & 2.775\,\majorrevision{$\pm$\,0.221} & \textbf{4.081}\,\majorrevision{$\pm$\,0.164} & \majorrevision{$+$1.306 ($7.3{\times}10^{-14}$)} \\
  & Real full-song (10) & 3.013\,\majorrevision{$\pm$\,0.169} & 2.974\,\majorrevision{$\pm$\,0.165} & \textbf{3.640}\,\majorrevision{$\pm$\,0.148} & \majorrevision{$+$0.667 ($1.5{\times}10^{-8}$)} \\
\midrule
\multicolumn{2}{l}{\textbf{Overall mean}} & 2.552\,\majorrevision{$\pm$\,0.066} & 3.428\,\majorrevision{$\pm$\,0.067} & \textbf{4.121}\,\majorrevision{$\pm$\,0.053} & \majorrevision{\textbf{$+$0.693} ($4.0{\times}10^{-43}$)} \\
\bottomrule
\end{tabular}
\end{table}

\section{Conclusion \& Discussion}

We presented \tool, a 500M flow-matching model that restores speech, singing voice, full-song mixtures, and instrumental music with a single set of weights. \textbf{\headroom} gates each domain between RL and a supervised anchor according to its reward headroom, slowing music fidelity degradation by roughly $2.5\times$ compared to uniform RL. \textbf{\csg} replaces the null reference with a temporally permuted copy of the sample's own conditioning, improving both quality and content accuracy without additional training. Together, they raise the mean opinion score of degraded inputs from 2.55 to 4.12 across six test sets.

\textbf{Limitations.}
Headroom slows but does not stop music fidelity drift when post-training continues (Figure~\ref{fig:headroom}b). Content fidelity on speech remains the main gap: WER stays above that of the noisy input (Table~\ref{tab:guidance_speech}), and speech-only systems built for low hallucination, such as UniPASE, preserve content better (Table~\ref{tab:main_speech}). The music \CSG recipe requires per-domain stream choices, and transfer is shown on only one speech model and one image model.

\textbf{Future Work.}
Text or visual prompts, such as transcripts~\citep{shen2027aurase}, lyrics, or lip videos, could supply the content evidence that degraded audio lacks; rewards that track fidelity more reliably would let RL continue after the current music rewards saturate; and \CSG could be applied to other tasks whose conditions are aligned with the output in time or space, such as video restoration.

\subsection*{AI use statement}

We used large language models \& agents in this work. They helped polish the writing and drafted parts of the manuscript, which the authors revised. They assisted retrieval and discovery, including searches for related work; the authors checked every citation in the paper. They also assisted research ideation and execution, including writing plotting and experiment-automation scripts; the authors designed the study, ran the experiments, and verified the code and results. We did not use generative AI to create synthetic datasets or to prove mathematical claims. The authors take full responsibility for the content of this paper.

\subsection*{Ethics statement}

Generative restoration can change content: our analysis shows that the restored speech can contain words that differ from the original. Restored audio should therefore not be treated as a faithful record of the original recording, for example in forensic or archival use where exact content matters. The listening test was conducted with 12 volunteer listeners who gave informed consent, received no compensation, and rated anonymized audio clips; no personal information was collected.

\subsection*{Reproducibility statement}

Appendix~\ref{sec:appendix_implementation} specifies the architecture, training data and degradation pipelines, training schedule, rewards, and all hyperparameters; Algorithm~\ref{alg:headroom} gives one iteration of the Headroom controller; Appendix~\ref{sec:appendix_evaluation} describes the test sets and metrics.

\subsubsection*{Acknowledgments}

The work of Zhizheng Wu is supported by the National Natural Science Foundation of China under Grant 62376237. This work is supported by the Program for Guangdong Introducing Innovative and Entrepreneurial Teams, Grant No. 2023ZT10X044.

\bibliography{iclr2027_conference}
\bibliographystyle{iclr2027_conference}

\appendix
\raggedbottom

\section{Implementation and Experiment Details}

\subsection{Implementation details}
\label{sec:appendix_implementation}

\paragraph{Representations.}
All audio is processed at 48\,kHz on a shared 50\,Hz frame grid. The target $x_0$ is a 128-bin log-Mel spectrogram of the clean signal at 24\,kHz (window and FFT size 1920, hop 480, 0--12\,kHz), normalized by a global mean and variance. The degraded input provides three frame-aligned condition streams: a power-law compressed STFT magnitude (FFT size 2048, hop 960, exponent 0.3; 1025 bins), layer-18 features of the Qwen3-ASR-1.7B audio encoder~\citep{shi2026qwen3} (1024 dimensions at 12.5\,Hz, computed from 16\,kHz audio), and layer-11 features of MuQ-large~\citep{zhu2025muq} (1024 dimensions at 25\,Hz, computed from 24\,kHz audio); both semantic streams are linearly interpolated to 50\,Hz. A frozen Vocos vocoder~\citep{siuzdak2023vocos} converts the restored Mel spectrogram to 24\,kHz audio, on which all objective metrics are computed; for the listening test, a Vocos-based bandwidth extension model~\citep{sharma2026vocosbwe} further upsamples it to 48\,kHz.

\paragraph{Denoised semantic encoders.}
The Qwen3-ASR and MuQ encoders are replaced by students trained with denoising representation distillation~\citep{rong2026pase,rong2026unipase}. A frozen teacher encodes the clean waveform, and a student initialized from the same weights is fully fine-tuned on the paired degraded waveform, produced by the same degradation pipeline as the restoration data, to minimize
\begin{equation}
\mathcal{L}_{\mathrm{DRD}} = \frac{1}{N}\sum_{n=1}^{N}\Bigl[\tfrac{1}{D}\bigl\lVert h^{\mathrm{s}}_n - h^{\mathrm{t}}_n\bigr\rVert_2^2 + 1 - \cos\bigl(h^{\mathrm{s}}_n, h^{\mathrm{t}}_n\bigr)\Bigr], \label{eq:drd}
\end{equation}
where $h^{\mathrm{s}}_n$ and $h^{\mathrm{t}}_n$ are the $D$-dimensional features of frame $n$ at the tapped layer, computed by the student from the degraded waveform and by the teacher from the clean one. Each student is trained for 100k steps on four 32\,GB GPUs with Adam ($\beta_1{=}0.9$, $\beta_2{=}0.95$, no weight decay), a peak learning rate of $5\times10^{-5}$ after 1k warm-up steps, gradient clipping at 1.0, and an average batch size of 16 (Qwen) or 8 (MuQ). Both students are frozen afterwards.

\paragraph{Backbone.}
The backbone stacks 25 LLaMA-style transformer blocks (hidden size 1024, 16 heads, feed-forward width 4096) with bidirectional attention. Each sample forms a sequence of a task token (voice, full-song, or instrumental restoration), an optional clean prompt, and the target frames; at each target frame, $x_t$ and the three condition streams are projected, concatenated, and fused by a linear layer. The timestep enters every block through adaptive RMSNorm. A small convolutional prenet denoises the STFT stream before fusion and is trained with an auxiliary MSE loss toward the clean STFT. The model has 470.5M parameters (referred to as 500M). The 200M model used in the model-scale and EMA ablations has 12 blocks (236M parameters) and is trained with a squared velocity loss, larger batches, and no condition dropout.

\paragraph{Data.}
Pre-training uses 1{,}021\,h of fullband speech from HiFi-TTS~\citep{bakhturina2021hi}, BibleTTS~\citep{meyer2022bibletts}, HQ-TTS, VCTK~\citep{yamagishi2019vctk}, AISHELL-3~\citep{AISHELL3}, and EARS~\citep{richter2024ears}; a six-language subset of Emilia~\citep{he2024emilia}; singing from the studio singing collection of AnyEnhance~\citep{zhang2025anyenhance} (607\,h) and from SingNet~\citep{gu2025singnet} vocals (2{,}135\,h); and 6{,}857\,h of SingNet music whose vocal and accompaniment stems are obtained by source separation, from which we build instrumental and full-song samples. Speech and singing are degraded with the AnyEnhance simulation pipeline~\citep{zhang2025anyenhance} (noise, reverberation, clipping, bandwidth limitation, and equalization), extended with packet loss and wind noise as in UniPASE~\citep{rong2026unipase}; music degradations follow SonicMaster~\citep{melechovsky2025sonicmaster} (dynamics, equalization, reverberation, bandwidth limitation, noise, and clipping). SFT keeps the top-ranked clips of each corpus: 500\,h of speech ranked by UTMOSv2~\citep{baba2024utmosv2}, 750\,h of singing ranked by DNSMOS OVRL, and 2{,}000\,h of music ranked by Audiobox Aesthetics~\citep{tjandra2025audioboxaes} production quality. Post-training uses speech and music prompts in equal proportion.

\paragraph{Training objective.}
Pre-training and SFT minimize the L1 form of Eq.~\ref{eq:fm} plus the prenet loss, with timesteps biased toward high noise levels. To learn the null condition used by CFG, 20\% of the samples zero each condition stream independently with probability 0.9. With probability 0.2, the clean first part of a clip serves as an in-context prompt for the rest.

\paragraph{Training stages.}
Pre-training (300k steps) and SFT (50k steps) run on four 80\,GB GPUs with Adam ($\beta_1{=}0.9$, $\beta_2{=}0.95$, weight decay 0.1) and about 96\,s of audio per GPU per batch; pre-training uses an inverse-square-root schedule with a peak learning rate of $10^{-4}$ after 32k warm-up steps, and SFT a constant learning rate of $10^{-5}$ after 1k warm-up steps. Post-training runs DiffusionNFT with Headroom from SFT-50k on a single 80\,GB GPU for up to 3k steps (deployed at 1k), with a learning rate of $2\times10^{-6}$ after 50 warm-up steps and cosine decay.

\paragraph{Post-training and Headroom.}
Each iteration generates $K{=}16$ rollouts for each of 8 prompts, balanced between speech and music, with a 10-step SDE Euler sampler (noise scale 0.2, applied for $t<0.5$), and uses them for 8 optimizer steps. The NFT loss uses $\beta{=}0.1$, the KL term penalizes the velocity difference to the frozen SFT-50k model ($\beta_\mathrm{KL}{=}10^{-3}$), and the SFT anchor is the flow-matching loss on clean targets. Headroom uses $q{=}0.10$, $\beta_f{=}0.90$, $\beta_s{=}0.99$, $\tau{=}0.2$, $a_\mathrm{min}{=}0$, and $\lambda{=}0.5$; the normalized slope is clipped to $[-4, 4]$, and the gate is fixed to $a_d{=}1$ for the first 20 iterations.

\paragraph{Rewards.}
Speech rewards combine DNSMOS OVRL (weight 0.2), CAM++~\citep{wang2023campplus} speaker similarity (0.4), and SpeechBERTScore on layer-9 features of mHuBERT-147~\citep{saeki2024speechbertscore,boito2024mhubert147} (0.4), the last two computed against the clean reference. Music rewards combine Mel-SSIM~\citep{wang2004ssim} (0.55), CLAP~\citep{clap} similarity to the clean reference (0.40), and the mean Audiobox Aesthetics score (0.05), computed after RMS-normalizing the audio. Each term is standardized within its rollout group, and the combined advantage is clipped at 1.5.

\paragraph{Inference and \CSG.}
Sampling uses a 20-step Euler solver; objective test clips (at most 15\,s) are restored in a single pass, and longer listening-test recordings in 10\,s chunks with 0.5\,s crossfades. \CSG permutes the condition in blocks of four frames (80\,ms), swapping the most dissimilar block pairs, measured by the cosine similarity of Qwen features (MuQ for music), until half of the blocks have moved. It swaps all three streams for speech and singing ($\omega=1.0$) and only MuQ for music ($\omega=0.5$), and runs the negative branch only for $t\in[0.1,0.7]$, which costs 32 forward evaluations per 20-step solve versus 40 for CFG\majorrevision{; Table~\ref{tab:efficiency} reports the measured inference speed and peak GPU memory on 1 GPU (batch size 1)}.

\begin{table}[!htb]
\begin{majorrevisiontable}
\centering
\caption{\majorrevision{Inference cost per guidance configuration (on 1 GPU, batch size 1). NFE: measured forward calls. \CSG is $13\%$ faster than CFG and adds no peak GPU memory.}}
\label{tab:efficiency}
\small
\setlength{\tabcolsep}{6pt}
\renewcommand{\arraystretch}{0.95}
\begin{tabular}{lccccc}
\toprule
\textbf{Configuration} & \textbf{Steps} & \textbf{NFE$\downarrow$} & \textbf{RTF$\downarrow$} & \textbf{Peak mem.$\downarrow$} & \textbf{vs.\ Base@20} \\
\midrule
Base@20       & 20 & \textbf{20} & \textbf{0.0892} & \textbf{4.681\,GiB} & 1.00$\times$ \\
\textbf{\CSG@20 (deployed)} & 20 & 32 & 0.1406 & \textbf{4.681\,GiB} & 1.58$\times$ \\
CFG@20        & 20 & 40          & 0.1615          & \textbf{4.681\,GiB} & 1.81$\times$ \\
\CSG$+$CFG@20 & 20 & 52          & 0.2168          & \textbf{4.681\,GiB} & 2.43$\times$ \\
\bottomrule
\end{tabular}
\end{majorrevisiontable}
\end{table}

\paragraph{Bandwidth extension for listening.}
The bandwidth extension model adopts the Vocos-based architecture~\citep{sharma2026vocosbwe} (14.2M parameters) but takes the Mel spectrogram of the restoration model as input and outputs 48\,kHz audio. It is trained as a GAN on band-limited inputs, first on 10.6k\,h of speech, singing, and music and then on 173\,h of fullband recordings.

\subsection{Baseline details}
\label{sec:appendix_baselines}

\textbf{Speech.} VoiceFixer~\citep{liu2022voicefixer}\footnote{\url{https://github.com/haoheliu/voicefixer}} is a unified speech restoration framework; AnyEnhance~\citep{zhang2025anyenhance} is a prompt-guided masked generative model for speech and singing; LLaSE-G1~\citep{kang2025llase}\footnote{\url{https://github.com/ASLP-lab/LLaSE-G1}} is a LLaMA-based enhancement model; PASE~\citep{rong2026pase}\footnote{\url{https://github.com/cisco-open/pase}} and UniPASE~\citep{rong2026unipase}\footnote{\url{https://github.com/Xiaobin-Rong/unipase}} are generative models designed for low hallucination, building on the phonological prior of WavLM and denoising representation distillation (DRD); UniSE~\citep{yan2025unise}\footnote{\url{https://github.com/alibaba/unified-audio}} is a decoder-only autoregressive language model; SenSE~\citep{li2025sense}\footnote{\url{https://github.com/ASLP-lab/SenSE}} generates semantic tokens that condition a flow-matching Mel generator; and RE-USE~\citep{fu2026rethinking}\footnote{\url{https://huggingface.co/nvidia/RE-USE}} is a universal speech enhancement model based on SEMamba~\citep{chao2024semamba}. All speech baselines except AnyEnhance are speech-only. \textbf{Music.} Mel2Mel$+$DiffWave~\citep{kandpal2022musicenhancement}\footnote{\url{https://github.com/nkandpa2/music_enhancement}} is a cascaded system that first enhances the Mel spectrogram and then synthesizes the waveform with a DiffWave vocoder~\citep{kong2021diffwave}; TF-Conformer~\citep{chae2023tfconformer}\footnote{\url{https://github.com/yoongi43/music_audio_enhancement_conformer}} is a music enhancement model based on the CMGAN architecture~\citep{cao2022cmgan}; SonicMaster~\citep{melechovsky2025sonicmaster}\footnote{\url{https://github.com/AMAAI-Lab/SonicMaster}} is a rectified-flow model built on MM-DiT blocks~\citep{esser2024sd3} that supports both blind and text-guided restoration; and MaskSR~\citep{li2024masksr} and AnyEnhance aligned with MERT~\citep{li2024mert} are masked generative models that predict DAC audio tokens~\citep{kumar2024high}. We train MaskSR and AnyEnhance (MERT) on our music data, building on the open-source AnyEnhance implementation~\citep{zhang2025anyenhance}; all other baselines are run on our test sets with their official checkpoints and inference code. For AnyEnhance, we use the full model of the original paper, provided by its authors, because the public repository releases only a smaller challenge-baseline version. The released RE-USE checkpoint differs from the one reported in its paper. \majorrevision{Table~\ref{tab:baseline_params} summarizes the trainable backbone parameter counts of all compared models.}

\begin{table}[!htb]
\begin{majorrevisiontable}
\centering
\caption{\majorrevision{Trainable backbone parameter counts of compared restoration models.}}
\label{tab:baseline_params}
\small
\setlength{\tabcolsep}{6pt}
\renewcommand{\arraystretch}{0.95}
\begin{tabular}{lc@{\hspace{24pt}}lc}
\toprule
\textbf{Speech / Singing Model} & \textbf{Params} & \textbf{Music Model} & \textbf{Params} \\
\midrule
VoiceFixer  & 117M   & Mel2Mel $+$ DiffWave & 57M \\
AnyEnhance  & 363.5M & TF-Conformer         & 2.5M \\
LLaSE-G1    & 1.07B  & SonicMaster          & 900M \\
PASE        & 429M   & MaskSR               & 335.7M \\
UniPASE     & 545.7M & AnyEnhance (MERT)    & 335.7M \\
UniSE       & 63M    &                      &     \\
SenSE       & 1,300M &                      &     \\
RE-USE      & 9.6M   &                      &     \\
\midrule
\textbf{\tool (Ours)} & \textbf{470.5M} & \textbf{\tool (Ours)} & \textbf{470.5M} \\
\bottomrule
\end{tabular}
\end{majorrevisiontable}
\end{table}

\subsection{Evaluation details}
\label{sec:appendix_evaluation}

\paragraph{Test sets.}
We use four simulated test sets for automatic evaluation. \textbf{LibriVox-GSR} (speech, 500 utterances) and \textbf{CCMusic-GSR} (singing, 500 utterances) are general speech/singing restoration benchmarks built by applying compound degradations---additive noise, reverberation, clipping, and bandwidth limitation---to clean sources from LibriVox~\citep{kearns2014librivox} and CCMusic acapella~\citep{ccmusic}, following the simulation pipeline of AnyEnhance~\citep{zhang2025anyenhance}. \textbf{MUSDB18} full-song and instrumental (500 clips each) use music from the MUSDB18 test split with the SonicMaster degradation pipeline~\citep{melechovsky2025sonicmaster}. For the subjective listening test (Table~\ref{tab:mos}), 12 participants rate six sets on a 1--5 MOS scale: four sets of real recordings (speech, singing, instrumental music, and full songs) and two simulated MUSDB18 sets (instrumental and full song)\majorrevision{, yielding $N{=}648$ matched 1:1:1 triplets ($1{,}944$ ratings). To avoid listener fatigue across six test sets, we compare against AnyEnhance as the representative baseline because it is the only baseline in Table~\ref{tab:main_speech} trained for both speech and singing and the strongest music baseline on all aesthetic metrics in Table~\ref{tab:main_music}}.

\paragraph{Automatic metrics.}
Metrics fall into two families.
\textbf{Perceptual quality} (reference-free):
DNSMOS~\citep{reddy2022dnsmos} SIG/BAK/OVRL (1--5, evaluated at 16\,kHz);
NISQA~\citep{mittag2021nisqa} (1--5, evaluated at 48\,kHz);
FAD (Fr\'{e}chet Audio Distance, lower is better);
Audiobox Aesthetics~\citep{tjandra2025audioboxaes} PQ/CE/CU.
\textbf{Content fidelity} (reference-based):
WER via faster-whisper large-v3, computed over the whole test set (total errors divided by total reference words);
SpeechBERTScore (SBS)~\citep{saeki2024speechbertscore} using HuBERT-base;
speaker similarity (SIM) via WavLM-based cosine similarity;
log-spectral distance (LSD, lower is better);
Mel-SSIM.
For music, both families should be read together: PQ rising while LSD or FAD worsens typically indicates stronger ``beautification'' rather than more faithful restoration.

\section{Extended Experiment Results}

\subsection{Headroom-Anchored RL}
\label{sec:appendix_headroom}

This section collects the Headroom results summarized in \S\ref{sec:exp_headroom}: the controller's state during training, the response of each schedule to \CSG, a speech-only RL baseline, and an ablation of the controller's EMA time constants.

\subsubsection{Controller dynamics}

\begin{figure}[!htb]
\centering
\includegraphics[width=\linewidth]{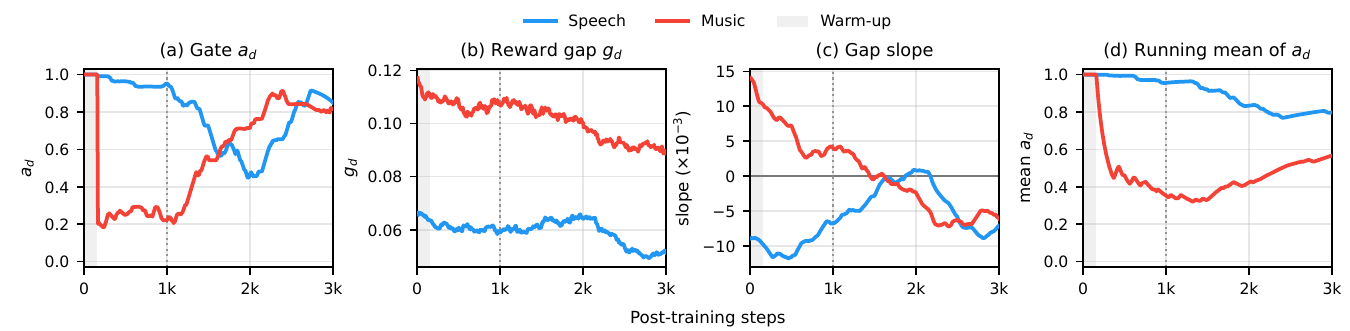}
\vspace{-20pt}
\caption{Headroom controller during the run of Figure~\ref{fig:headroom}. (a)~Gate $a_d$; (b)~reward gap $g_d$ (Eq.~\ref{eq:gap}); (c)~gap slope (Eq.~\ref{eq:slope}), which closes the gate when positive; (d)~running mean of $a_d$, the average weight on the RL term so far. Curves in (a)--(c) are moving averages over $\pm$320 steps; shading marks the 20-iteration warm-up, during which $a_d{=}1$. Dotted lines mark the deployed 1k checkpoint.}
\label{fig:headroom_controller}
\end{figure}

Figure~\ref{fig:headroom_controller} traces the controller during the Headroom run of Figure~\ref{fig:headroom}. After the 20-iteration warm-up, the music gap widens and the music gate closes: over steps 160--1k it averages 0.23 and is below 0.5 in 78\% of iterations, so music is trained mostly through the SFT anchor. The speech gap keeps narrowing and the speech gate stays open (mean 0.95). By the deployed 1k checkpoint, the running mean of $a_d$ is 0.35 for music and 0.96 for speech. After 1k the pattern reverses: the speech gate falls to 0.71 on average over 1k--2k, while the music gap starts to narrow and the music gate reopens, averaging 0.50 over 1k--2k and 0.86 over 2k--3k. Headroom's music LSD keeps rising over this interval (Figure~\ref{fig:headroom}b), so the controller slows the drift relative to Fully-RL but does not stop it; this is why we deploy the 1k checkpoint.

\subsubsection{Adaptive gate vs.\ fixed mixture}

Table~\ref{tab:adaptive_vs_fixed} compares the adaptive Headroom gate against a fixed $a_d{\equiv}0.5$ SFT--RL mixture at the deployment setting; the unguided trajectories are in Figure~\ref{fig:headroom}(b,\,c). Both start from identical initialization, data, reward, and budget. At 1k the two are comparable, with the fixed mixture slightly ahead on speech (NISQA 4.611 vs.\ 4.590, WER 0.2200 vs.\ 0.2244); by 3k its music LSD reaches 8.819, while Headroom's is 7.698.

\begin{table}[!htb]
\centering
\caption{Adaptive Headroom vs.\ a fixed $a_d{\equiv}0.5$ SFT--RL mixture with \CSG ($\omega=1.0$ for speech, $\omega=0.5$ for music). Same initialization, data, reward, and training budget; only the mixing rule differs. \textbf{Bold}: better of the two schedules at each checkpoint.}
\label{tab:adaptive_vs_fixed}
\small
\setlength{\tabcolsep}{5pt}
\renewcommand{\arraystretch}{0.95}
\begin{tabular}{lccccc}
\toprule
\textbf{Training} & \textbf{NISQA$\uparrow$} & \textbf{WER$\downarrow$} & \textbf{LSD$\downarrow$} & \textbf{FAD$\downarrow$} & \textbf{PQ$\uparrow$} \\
\midrule
Headroom-1k  & 4.590 & 0.2244 & \textbf{6.963} & \textbf{0.084} & 7.335 \\
Fixed-0.5-1k & \textbf{4.611} & \textbf{0.2200} & 7.037 & 0.088 & \textbf{7.436} \\
\midrule
Headroom-2k  & \textbf{4.608} & 0.2246 & \textbf{7.262} & 0.101 & \textbf{7.297} \\
Fixed-0.5-2k & 4.603 & \textbf{0.2217} & 7.587 & \textbf{0.097} & 7.207 \\
\midrule
Headroom-3k  & 4.619 & \textbf{0.2205} & \textbf{7.698} & \textbf{0.097} & \textbf{7.319} \\
Fixed-0.5-3k & \textbf{4.635} & 0.2274 & 8.819 & 0.118 & 7.251 \\
\bottomrule
\end{tabular}
\end{table}

\subsubsection{Interaction with \CSG}

Table~\ref{tab:interaction} crosses two training schedules with two inference modes; its last three rows compare the gain from \CSG under each schedule. On music, \CSG improves Headroom's LSD by 0.069 but worsens Fully-RL's by 0.195, a difference of 0.264; the gains in NISQA, SSIM, PQ, and CE are also larger under Headroom. The same trend holds against the SFT-50k starting point: \CSG raises NISQA by 0.289 there, by 0.227 on Headroom-1k, and by 0.189 on Fully-RL-1k. \CSG thus has less to add the more RL updates a model has received, and Headroom, which gates RL and keeps the SFT anchor, leaves more of this room for guidance.

\begin{table}[!htb]
\centering
\caption{Training $\times$ inference 2$\times$2 factorial. Both arms start from SFT-50k with the same 1k-step budget; speech uses \CSG $\omega=1.0$, music uses $\omega=0.5$. \textbf{Bold}: best of the four runs per column. The last three rows give the gain from adding \CSG under each schedule, signed so that positive means improvement, and the difference between the two gains\majorrevision{; $*$: 20{,}000-sample paired bootstrap 95\% CI excludes zero ($n{=}500$; for LSD, the 95\% CI is $[+0.219, +0.308]$)}.}
\label{tab:interaction}
\small
\setlength{\tabcolsep}{3pt}
\renewcommand{\arraystretch}{0.95}
\begin{tabular}{llccccccc}
\toprule
\textbf{Training} & \textbf{Inference} & \textbf{NISQA$\uparrow$} & \textbf{WER$\downarrow$} & \textbf{LSD$\downarrow$} & \textbf{SSIM$\uparrow$} & \textbf{FAD$\downarrow$} & \textbf{PQ$\uparrow$} & \textbf{CE$\uparrow$} \\
\midrule
Fully-RL-1k & base & 4.453 & 0.2385 & 6.987 & 0.6899 & 0.098 & 7.356 & 6.995 \\
Fully-RL-1k & $+$CSG & \textbf{4.642} & \textbf{0.2244} & 7.182 & \textbf{0.6904} & 0.090 & \textbf{7.480} & \textbf{7.063} \\
Headroom-1k & base & 4.363 & 0.2516 & 7.032 & 0.6794 & 0.090 & 7.172 & 6.873 \\
Headroom-1k & $+$CSG & 4.590 & \textbf{0.2244} & \textbf{6.963} & 0.6821 & \textbf{0.084} & 7.335 & 6.975 \\
\midrule
\multicolumn{2}{l}{CSG gain, Headroom} & $+$0.227 & $+$0.0272 & $+$0.069 & $+$0.0027 & $+$0.006 & $+$0.163 & $+$0.102 \\
\multicolumn{2}{l}{CSG gain, Fully-RL} & $+$0.189 & $+$0.0141 & $-$0.195 & $+$0.0005 & $+$0.008 & $+$0.124 & $+$0.068 \\
\multicolumn{2}{l}{Difference} & $+$0.038\majorrevision{$^*$} & $+$0.0131 & $+$0.264\majorrevision{$^*$} & $+$0.0022\majorrevision{$^*$} & $-$0.002 & $+$0.039\majorrevision{$^*$} & $+$0.034\majorrevision{$^*$} \\
\bottomrule
\end{tabular}
\end{table}

\subsubsection{Speech-only RL}

An alternative to per-domain gating is to optimize speech alone. Starting from the same SFT-50k checkpoint, we disable music rollouts and the SFT anchor and train with Fully-RL on speech for 10k steps, using a six-term speech reward (DNSMOS SIG/BAK/OVRL, NISQA, SBS, and SIM with weights 0.05/0.05/0.10/0.20/0.35/0.25); we select the 7k checkpoint, where OVRL plateaus. With \CSG, this model reaches LibriVox OVRL 3.415 and NISQA 4.896, versus 3.353 and 4.590 for Headroom-1k. Its music fidelity, however, degrades because the shared weights drift without any music signal: unguided on MUSDB18, LSD rises from 7.032 to 7.641 and SSIM falls from 0.679 to 0.668 relative to Headroom-1k, while PQ (7.317 vs.\ 7.172) and FAD (0.072 vs.\ 0.090) improve---the pattern of aesthetic gains without fidelity described in Appendix~\ref{sec:appendix_evaluation}. A model that serves all domains with one set of weights therefore cannot be tuned for speech alone without giving up music fidelity.

\majorrevision{To further examine how closing the music gate ($a_{\text{music}}\to 0$) protects the shared weights, we probe the full-model gradients ($g^{\text{RL}} = \nabla_\theta\mathcal{L}_{\text{NFT}}$ and $g^{\text{SFT}} = \nabla_\theta\mathcal{L}_{\text{SFT}}$) across all 365 trainable parameter tensors of the 500M DiT over 128 speech and 128 music rollouts (Table~\ref{tab:grad_probe}). Closing $a_{\text{music}}$ does not stop music training; instead, it switches the music update from $g_{\text{music}}^{\text{RL}}$ to the clean-target anchor $g_{\text{music}}^{\text{SFT}}$. At Headroom-1k, $g_{\text{music}}^{\text{RL}}$ opposes $g_{\text{music}}^{\text{SFT}}$ in $85.5\%$ of parameter layers ($\cos = -0.305$), so closing the gate removes updates that directly hurt the music distribution. Meanwhile, $g_{\text{music}}^{\text{SFT}}$ has the same norm as $g_{\text{speech}}^{\text{RL}}$ ($0.206$ vs.\ $0.204$) and is nearly orthogonal to it in $60.6\%$ of layers ($\lvert\cos\rvert < 0.1$, global $\cos = -0.045$), anchoring the shared weights to clean music without interfering with speech RL.}

\begin{table}[!htb]
\begin{majorrevisiontable}
\centering
\caption{\majorrevision{Full-model gradient probing across all 365 trainable parameter tensors of the 500M model (128 speech and 128 music rollouts).}}
\label{tab:grad_probe}
\scriptsize
\setlength{\tabcolsep}{3.5pt}
\begin{tabular}{lccccc}
\toprule
\textbf{Checkpoint} & $\cos(g_{\text{music}}^{\text{RL}},\, g_{\text{music}}^{\text{SFT}})$ & $\cos < 0$ (\%) & $\cos(g_{\text{speech}}^{\text{RL}},\, g_{\text{music}}^{\text{SFT}})$ & $\lvert\cos\rvert < 0.1$ (\%) & $\lVert g_{\text{speech}}^{\text{RL}}\rVert_2$ / $\lVert g_{\text{music}}^{\text{SFT}}\rVert_2$ \\
\midrule
SFT-50k     & $-$0.207          & 80.3\%          & $+$0.028          & 62.7\%          & 0.221 / 0.132 \\
\textbf{Headroom-1k} & \textbf{$-$0.305} & \textbf{85.5\%} & \textbf{$-$0.045} & \textbf{60.6\%} & \textbf{0.204} / \textbf{0.206} \\
\bottomrule
\end{tabular}
\end{majorrevisiontable}
\end{table}

\subsubsection{EMA time constants}

Table~\ref{tab:hr_ema} varies the two EMA decay rates of the controller. This ablation uses the 200M model with one training seed per setting; all other settings, including $\tau{=}0.2$, $q{=}0.10$, and $a_{\min}{=}0$, match the 500M runs. A faster fast EMA ($\beta_f{=}0.80$) protects music later in training (MUSDB18 LSD at 2k: 8.075 vs.\ 8.722) but overreacts to short-term fluctuations in the speech gap: the speech gate drops to 0.67--0.71 and LibriVox NISQA is lower at every checkpoint (4.498 vs.\ 4.580 at 3k). A slower slow EMA ($\beta_s{=}0.995$) keeps the speech gate near 1 throughout and otherwise stays close to the default; with a single seed, these differences cannot be separated from noise. The default is therefore the most balanced shared setting, and the trade-off seen with $\beta_f{=}0.80$ suggests that per-domain time constants could help. We did not sweep $\tau$, $q$, or $a_{\min}$.

\begin{table}[!htb]
\centering
\caption{Headroom EMA time-constant ablation on the 200M model (one training seed per setting; unguided). The default uses $\beta_f{=}0.90$ and $\beta_s{=}0.99$. Mean gate: average $a_d$ over the preceding 1k steps. \textbf{Bold}: best within each checkpoint.}
\label{tab:hr_ema}
\small
\setlength{\tabcolsep}{4pt}
\renewcommand{\arraystretch}{0.95}
\begin{tabular}{llccccccc}
\toprule
& & \multicolumn{2}{c}{\textbf{LibriVox-GSR}} & \multicolumn{3}{c}{\textbf{MUSDB18}} & \multicolumn{2}{c}{\textbf{Mean gate}} \\
\cmidrule(lr){3-4}\cmidrule(lr){5-7}\cmidrule(lr){8-9}
\textbf{Step} & \textbf{Setting} & \textbf{OVRL$\uparrow$} & \textbf{NISQA$\uparrow$} & \textbf{LSD$\downarrow$} & \textbf{SSIM$\uparrow$} & \textbf{FAD$\downarrow$} & \textbf{Speech} & \textbf{Music} \\
\midrule
\multirow{3}{*}{1k} & Default            & \textbf{3.350} & 4.532 & 7.150 & \textbf{0.678} & 0.099 & 0.969 & 0.529 \\
 & $\beta_f{=}0.80$  & 3.339 & 4.490 & 7.309 & 0.674 & 0.107 & 0.708 & 0.543 \\
 & $\beta_s{=}0.995$ & 3.345 & \textbf{4.539} & \textbf{6.981} & \textbf{0.678} & \textbf{0.096} & 0.968 & 0.494 \\
\midrule
\multirow{3}{*}{2k} & Default            & \textbf{3.377} & \textbf{4.581} & 8.722 & 0.651 & \textbf{0.107} & 0.851 & 0.840 \\
 & $\beta_f{=}0.80$  & 3.344 & 4.471 & \textbf{8.075} & \textbf{0.663} & 0.118 & 0.675 & 0.694 \\
 & $\beta_s{=}0.995$ & 3.364 & 4.576 & 8.610 & 0.657 & 0.108 & 0.965 & 0.856 \\
\midrule
\multirow{3}{*}{3k} & Default            & \textbf{3.392} & 4.580 & 8.017 & 0.663 & 0.113 & 0.851 & 0.349 \\
 & $\beta_f{=}0.80$  & 3.361 & 4.498 & \textbf{7.746} & \textbf{0.667} & \textbf{0.106} & 0.670 & 0.486 \\
 & $\beta_s{=}0.995$ & 3.387 & \textbf{4.639} & 7.954 & 0.665 & 0.110 & 0.980 & 0.418 \\
\bottomrule
\end{tabular}
\end{table}

\subsection{Condition-Swap Guidance}
\label{sec:appendix_csg}

This section collects the \CSG results summarized in \S\ref{sec:exp_csg}: details of the guidance comparison, the guidance-strength sweep, and ablations of the swapped streams and the swap settings. Transfer to other models follows in Appendix~\ref{sec:appendix_transfer}.
\subsubsection{Guidance comparison details}
\label{sec:appendix_guidance_music}

All methods in Table~\ref{tab:guidance_speech} use the same Headroom-1k model and 20-step solver, and every perturbation is restricted to the target frames, leaving the task and prompt tokens intact. CFG zeroes the same condition streams that \CSG permutes; its strength 1.5 is the conventional scale $1+\omega$, i.e., $\omega=0.5$ in Eq.~\ref{eq:cfg}. PAG perturbs target-to-target attention; SEG smooths the query on the 1D packed sequence; SAG recomputes $\mathrm{softmax}(QK^{\top})$ at an intermediate layer with 1D temporal blur; \majorrevision{EMAG~\citep{yadav2026emag} maintains an exponential moving average of self-attention maps across solver steps and replaces the middle layer with the largest attention change;} and autoguidance uses the PT-300k checkpoint as the weaker model. PAG, SEG, and SAG act on the middle block (layer 12 of 25). SSG swaps hidden-state tokens along the sequence; we pair tokens by mutual selection, because exact greedy pairing would have to be recomputed in every block at every solver step (500 times per file for our 25-block model with 20 steps), whereas \CSG computes its pairing once per input. Starting from the hyperparameters recommended in each original paper, we tried about three settings per method and report the best-performing one in Table~\ref{tab:guidance_speech}; SAG uses its published reference configuration (scale 0.75, kernel 9, $\sigma=1$) directly. The NISQA of \CSG (4.590) is higher than that of all \majorrevision{six} condition-free methods at every setting we tried; the strongest is SEG at $s=2.0$, $\sigma=8$ (4.457). At its best-NISQA strength ($s=2.0$), autoguidance raises WER to 0.2751, above the unguided 0.2516, so its perceptual gain comes at the cost of content accuracy. Table~\ref{tab:guidance_music} repeats the comparison on MUSDB18 full songs.

\begin{table}[!htb]
\centering
\caption{Guidance mechanisms compared on MUSDB18 full songs. Same setup as Table~\ref{tab:guidance_speech}. \textbf{Bold}/\underline{underline}: best/second-best per column. \CSG attains the best LSD--aesthetics trade-off. SSG-token wins SSIM; \majorrevision{EMAG and} SAG win FAD under the 24\,kHz corpus-level setup used here but SAG's native-setup FAD is $0.557$ vs.\ $0.247$ for \CSG.}
\label{tab:guidance_music}
\small
\setlength{\tabcolsep}{5pt}
\renewcommand{\arraystretch}{0.95}
\begin{tabular}{lcccccc}
\toprule
\textbf{Method} & \textbf{FAD$\downarrow$} & \textbf{LSD$\downarrow$} & \textbf{SSIM$\uparrow$} & \textbf{PQ$\uparrow$} & \textbf{CE$\uparrow$} & \textbf{CU$\uparrow$} \\
\midrule
Base                         & 0.090 & 7.032 & 0.679 & 7.172 & 6.873 & 7.019 \\
CFG 1.5                      & 0.086 & 7.101 & 0.677 & 7.284 & 6.933 & 7.112 \\
SSG-token 0.5                & 0.087 & 7.031 & \textbf{0.689} & \underline{7.292} & 6.910 & \underline{7.126} \\
\majorrevision{EMAG 1.5}     & \majorrevision{\textbf{0.059}} & \majorrevision{7.279} & \majorrevision{0.668} & \majorrevision{7.262} & \majorrevision{6.909} & \majorrevision{7.074} \\
PAG 0.5                      & 0.094 & \underline{6.964} & \underline{0.683} & 7.098 & 6.785 & 6.957 \\
SEG 0.5, $\sigma=8$          & 0.086 & 7.052 & 0.678 & 7.272 & \underline{6.946} & 7.118 \\
SAG 0.75, $\sigma=1$, $k=9$  & \underline{0.062} & 7.085 & 0.678 & 7.172 & 6.851 & 7.009 \\
Autoguidance 0.5             & 0.084 & 7.092 & 0.676 & 7.267 & 6.933 & 7.097 \\
\CSG 0.5                     & 0.084 & \textbf{6.963} & 0.682 & \textbf{7.335} & \textbf{6.975} & \textbf{7.165} \\
\bottomrule
\end{tabular}
\end{table}

\subsubsection{Guidance-strength sweep}

\begin{figure}[!htb]
\centering
\includegraphics[width=\linewidth]{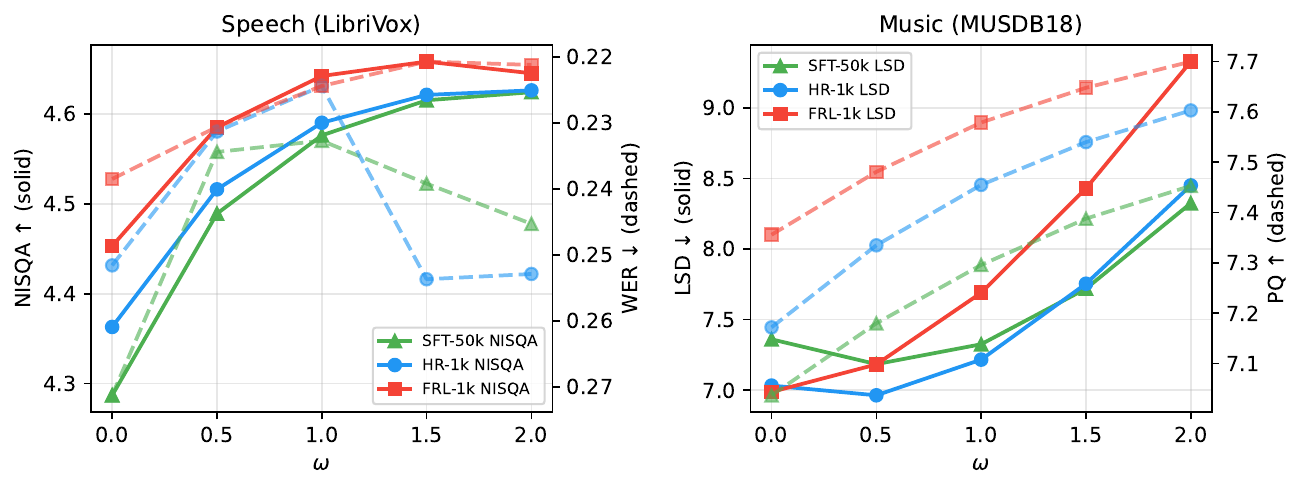}
\caption{Guidance strength ($\omega$) sweep. Left: speech NISQA (solid) and WER (dashed, inverted). Right: music LSD (solid) and PQ (dashed).}
\label{fig:omega_sweep}
\end{figure}

Table~\ref{tab:omega_sweep} and Figure~\ref{fig:omega_sweep} show the full $\omega$ sweep. On speech, NISQA gains flatten beyond $\omega{=}1.0$, while WER rebounds at $\omega{\geq}1.5$ for the Headroom and SFT checkpoints. On music, PQ rises monotonically with $\omega$, whereas LSD improves only at $\omega{=}0.5$ (for SFT-50k and Headroom-1k) and worsens steadily beyond it; $\omega{=}0.5$ is therefore the only strength that improves both.

\begin{table}[!htb]
\centering
\caption{Full $\omega$ sweep on LibriVox (speech) and MUSDB18 (music). Three training checkpoints $\times$ five guidance strengths. Speech CSG uses all-stream swap; music CSG uses MuQ-only. $\omega=0$ is the unguided baseline.}
\label{tab:omega_sweep}
\small
\setlength{\tabcolsep}{4pt}
\renewcommand{\arraystretch}{0.95}
\begin{tabular}{lcccccc}
\toprule
& \multicolumn{3}{c}{\textbf{NISQA$\uparrow$ (speech)}} & \multicolumn{3}{c}{\textbf{WER$\downarrow$ (speech)}} \\
\cmidrule(lr){2-4}\cmidrule(lr){5-7}
$\omega$ & SFT-50k & HR-1k & FRL-1k & SFT-50k & HR-1k & FRL-1k \\
\midrule
0   & 4.287 & 4.363 & 4.453 & 0.2713 & 0.2516 & 0.2385 \\
0.5 & 4.489 & 4.516 & 4.585 & 0.2344 & 0.2313 & 0.2306 \\
1.0 & 4.576 & 4.590 & 4.642 & \textbf{0.2327} & \textbf{0.2244} & 0.2244 \\
1.5 & 4.615 & 4.621 & \textbf{4.658} & 0.2392 & 0.2537 & \textbf{0.2207} \\
2.0 & \textbf{4.624} & \textbf{4.626} & 4.645 & 0.2453 & 0.2529 & 0.2212 \\
\midrule
& \multicolumn{3}{c}{\textbf{LSD$\downarrow$ (music)}} & \multicolumn{3}{c}{\textbf{PQ$\uparrow$ (music)}} \\
\cmidrule(lr){2-4}\cmidrule(lr){5-7}
$\omega$ & SFT-50k & HR-1k & FRL-1k & SFT-50k & HR-1k & FRL-1k \\
\midrule
0   & 7.360 & 7.032 & \textbf{6.987} & 7.037 & 7.172 & 7.356 \\
0.5 & \textbf{7.184} & \textbf{6.963} & 7.182 & 7.180 & 7.335 & 7.480 \\
1.0 & 7.325 & 7.216 & 7.690 & 7.296 & 7.455 & 7.579 \\
1.5 & 7.719 & 7.754 & 8.430 & 7.388 & 7.540 & 7.648 \\
2.0 & 8.325 & 8.451 & 9.329 & \textbf{7.453} & \textbf{7.603} & \textbf{7.700} \\
\bottomrule
\end{tabular}
\end{table}

\subsubsection{Condition-stream ablation}
\label{sec:appendix_stream}

Tables~\ref{tab:stream_speech} and~\ref{tab:stream_music} ablate which conditioning streams to swap. On speech, swapping all three streams gives the best joint NISQA--WER point. On music, swapping MuQ alone or STFT alone gives similar LSD (7.216 and 7.214), swapping both raises it sharply (8.394), and only swapping MuQ also raises the aesthetic scores; we therefore swap MuQ alone.

\begin{table}[!htb]
\centering
\caption{Condition-stream ablation on LibriVox speech ($\omega=1.0$). \textbf{Bold}: best per column.}
\label{tab:stream_speech}
\small
\setlength{\tabcolsep}{5pt}
\renewcommand{\arraystretch}{0.95}
\begin{tabular}{lccccccc}
\toprule
\textbf{Swapped conditions} & \textbf{SIG$\uparrow$} & \textbf{BAK$\uparrow$} & \textbf{OVRL$\uparrow$} & \textbf{NISQA$\uparrow$} & \textbf{SBS$\uparrow$} & \textbf{SIM$\uparrow$} & \textbf{WER$\downarrow$} \\
\midrule
None                 & 3.593 & 4.162 & 3.339 & 4.363 & 0.789 & 0.934 & 0.2516 \\
Qwen                 & 3.593 & 4.165 & 3.341 & 4.392 & 0.794 & 0.936 & 0.2411 \\
MuQ                  & 3.596 & 4.164 & 3.343 & 4.408 & 0.791 & 0.935 & 0.2396 \\
STFT                 & 3.589 & 4.158 & 3.334 & 4.432 & 0.794 & 0.938 & 0.2307 \\
Qwen $+$ MuQ         & \textbf{3.601} & \textbf{4.171} & \textbf{3.355} & 4.466 & 0.795 & 0.938 & 0.2407 \\
MuQ $+$ STFT         & 3.588 & 4.164 & 3.342 & 4.529 & 0.798 & 0.939 & 0.2404 \\
Qwen $+$ MuQ $+$ STFT & 3.594 & 4.170 & 3.353 & \textbf{4.590} & \textbf{0.800} & \textbf{0.941} & \textbf{0.2244} \\
\bottomrule
\end{tabular}
\end{table}

\begin{table}[!htb]
\centering
\caption{Condition-stream ablation on MUSDB18 polyphonic music. \textbf{Bold}: best per column. All rows fix $\omega=1.0$ to isolate stream choice; the deployed music setting is MuQ-only at $\omega=0.5$.}
\label{tab:stream_music}
\small
\setlength{\tabcolsep}{5pt}
\renewcommand{\arraystretch}{0.95}
\begin{tabular}{lcccccc}
\toprule
\textbf{Swapped conditions} & \textbf{FAD$\downarrow$} & \textbf{LSD$\downarrow$} & \textbf{SSIM$\uparrow$} & \textbf{PQ$\uparrow$} & \textbf{CE$\uparrow$} & \textbf{CU$\uparrow$} \\
\midrule
None                  & 0.090 & \textbf{7.032} & 0.679 & 7.172 & 6.873 & 7.019 \\
MuQ                   & \textbf{0.087} & 7.216 & 0.678 & 7.455 & 7.039 & 7.261 \\
STFT                  & 0.097 & 7.214 & \textbf{0.690} & 7.141 & 6.811 & 6.937 \\
MuQ $+$ STFT          & 0.129 & 8.394 & 0.675 & 7.578 & 7.068 & 7.315 \\
Qwen $+$ MuQ $+$ STFT & 0.143 & 8.670 & 0.668 & \textbf{7.596} & \textbf{7.080} & \textbf{7.327} \\
\bottomrule
\end{tabular}
\end{table}

\subsubsection{Swap settings}
\label{sec:appendix_swap}

Table~\ref{tab:hparam} varies one \CSG setting at a time from the deployed configuration. Larger swap ratios help: swapping every chunk (ratio 1.0) gives the best WER and NISQA, slightly better than the ratio of 0.5 used for all reported results\majorrevision{; we kept ratio 0.5 in the main tables because it was fixed on the validation split before test evaluation}. The guidance window must start early: guiding only in the second half ($[0.5, 1.0]$) is worse than no guidance on WER, the deployed window $[0.1, 0.7]$ gives the best WER, and $[0.0, 0.5]$ gives the best NISQA. Similar pairing is clearly worse than dissimilar pairing \majorrevision{(raising speech WER to $0.2583$ and yielding music LSD $7.001$ vs.\ $6.963$ for dissimilar pairing, confirming that fidelity gains require breaking temporal alignment)}. Random pairing comes close in this run (WER 0.2307 vs.\ 0.2244), but its WER varies across sampling seeds (0.2307, 0.2531, and 0.2313), whereas dissimilar pairing is deterministic.

\begin{table}[!htb]
\centering
\caption{Swap-setting ablation on LibriVox (500M, HR-1k, $\omega=1.0$). Each row changes one setting from the deployed configuration (policy=dissimilar, ratio=0.5, window=$[0.1,0.7]$). \textbf{Bold}: best in each group.}
\label{tab:hparam}
\small
\setlength{\tabcolsep}{5pt}
\renewcommand{\arraystretch}{0.95}
\begin{tabular}{llccc}
\toprule
\textbf{Axis} & \textbf{Setting} & \textbf{WER$\downarrow$} & \textbf{$\Delta$NISQA} & \textbf{NISQA$\uparrow$} \\
\midrule
---     & base (no guidance)  & 0.2516 & ---   & 4.363 \\
---     & deployed            & 0.2244 & $+$0.227 & 4.590 \\
\midrule
policy  & random              & 0.2307 & $+$0.226 & 4.588 \\
policy  & similar             & 0.2583 & $+$0.192 & 4.555 \\
\midrule
ratio   & 0.25                & 0.2410 & $+$0.153 & 4.516 \\
ratio   & 0.75                & 0.2389 & $+$0.256 & 4.618 \\
ratio   & \textbf{1.0}        & \textbf{0.2215} & $+$\textbf{0.258} & \textbf{4.621} \\
\midrule
window  & $[0.0,\,0.5]$       & \textbf{0.2374} & $+$\textbf{0.316} & \textbf{4.679} \\
window  & $[0.0,\,1.0]$       & 0.2435 & $+$0.302 & 4.665 \\
window  & $[0.5,\,1.0]$       & 0.2583 & $+$0.030 & 4.393 \\
\bottomrule
\end{tabular}
\end{table}

\subsubsection{\majorrevision{WER decomposition}}
\label{sec:appendix_wer}

\majorrevision{Table~\ref{tab:wer_decomp} decomposes the LibriVox WER into substitution (S\%), deletion (D\%), and insertion (I\%) error rates relative to the reference word count. Because Whisper is trained on noisy speech, it is already robust to the raw degraded input. Generative restoration recovers masked speech segments and cuts deletion errors nearly in half ($4.96\%\to 2.78\%$); however, where compound distortions destroy acoustic cues, the model synthesizes phonetically similar words that differ from the transcript, raising substitutions ($11.75\%\to 18.03\%$). \CSG reduces insertion hallucinations from $4.35\%$ to $2.99\%$ (below the noisy input's $4.38\%$) and lowers substitutions to $16.57\%$. Combining \CSG with CFG further reduces substitutions to $15.92\%$ and lowers overall WER to $0.2175$.}

\begin{table}[!htb]
\begin{majorrevisiontable}
\centering
\caption{\majorrevision{WER decomposition on LibriVox-GSR (Whisper, 500 utterances). S\%, D\%, and I\% denote substitution, deletion, and insertion rates relative to total reference words.}}
\label{tab:wer_decomp}
\small
\setlength{\tabcolsep}{6pt}
\renewcommand{\arraystretch}{0.95}
\begin{tabular}{lcccc}
\toprule
\textbf{Configuration (500M)} & \textbf{WER$\downarrow$} & \textbf{S\%$\downarrow$} & \textbf{D\%$\downarrow$} & \textbf{I\%$\downarrow$} \\
\midrule
Noisy input        & 0.2109 & 11.75 & 4.96 & 4.38 \\
\midrule
HR-1k, Base        & 0.2516 & 18.03 & 2.78 & 4.35 \\
HR-1k $+$ CFG      & 0.2324 & 16.14 & \textbf{2.68} & 4.43 \\
HR-1k $+$ \CSG     & 0.2244 & 16.57 & 2.88 & \textbf{2.99} \\
HR-1k $+$ \CSG$+$CFG & \textbf{0.2175} & \textbf{15.92} & 2.78 & 3.05 \\
\bottomrule
\end{tabular}
\end{majorrevisiontable}
\end{table}

\subsection{Transferability}
\label{sec:appendix_transfer}

We apply \CSG, without retraining, to two other restoration models: a discrete-token speech enhancement model and a latent-diffusion image restoration model.

\subsubsection{Discrete-token speech enhancement}
\label{sec:appendix_transfer_discrete}

Table~\ref{tab:transfer_discrete} shows the full results of applying \CSG to AnyEnhance~\citep{zhang2025anyenhance}, a discrete masked-token speech enhancement model. \CSG and CFG both improve content metrics (WER, SBS) while slightly reducing background quality (BAK, NISQA). Combining the two ($\omega{=}0.5$ each) yields the best OVRL and SIM.

\begin{table}[!htb]
\centering
\caption{\CSG on a discrete masked-token audio model (LibriVox, Whisper-large WER). \textbf{Bold}: best per column. WER uses a different ASR pipeline from Table~\ref{tab:main_speech} and is not cross-comparable.}
\label{tab:transfer_discrete}
\small
\setlength{\tabcolsep}{5pt}
\renewcommand{\arraystretch}{0.95}
\begin{tabular}{lccccccc}
\toprule
\textbf{Configuration} & \textbf{WER$\downarrow$} & \textbf{SIG$\uparrow$} & \textbf{BAK$\uparrow$} & \textbf{OVRL$\uparrow$} & \textbf{NISQA$\uparrow$} & \textbf{SBS$\uparrow$} & \textbf{SIM$\uparrow$} \\
\midrule
Baseline                      & 0.207 & 3.547 & \textbf{4.142} & 3.309 & \textbf{4.345} & 0.821 & 0.957 \\
$+$ \CSG (swap, $\omega=1.0$) & 0.188 & \textbf{3.561} & 4.113 & 3.310 & 4.224 & \textbf{0.829} & 0.960 \\
$+$ CFG (drop, $\omega=1.0$)  & \textbf{0.187} & 3.553 & 4.109 & 3.301 & 4.171 & \textbf{0.829} & 0.960 \\
$+$ \CSG$+$CFG ($0.5$+$0.5$)  & 0.197 & 3.560 & 4.120 & \textbf{3.313} & 4.180 & \textbf{0.829} & \textbf{0.961} \\
\bottomrule
\end{tabular}
\end{table}

\subsubsection{Image restoration}
\label{sec:appendix_diffbir}

To test whether \CSG generalizes beyond audio, we apply it to DiffBIR~\citep{lin2024diffbir}, a blind image restoration model based on a ControlNet-conditioned latent diffusion architecture. We permute the VAE-encoded condition along spatial blocks and apply guidance within diffusion steps $[0.1, 0.7]$, mirroring the temporal-chunk strategy used for audio. Table~\ref{tab:diffbir} shows results on three super-resolution benchmarks, RealSR~\citep{cai2019realsr}, DRealSR~\citep{wei2020drealsr}, and DIV2K~\citep{agustsson2017div2k}, measured by PSNR, SSIM~\citep{wang2004ssim}, LPIPS~\citep{zhang2018lpips}, DISTS~\citep{ding2022dists}, and NIQE~\citep{mittal2013niqe}. \CSG consistently improves SSIM, LPIPS, DISTS, and NIQE across all three datasets; only DRealSR-Val shows a small PSNR drop (23.410$\to$23.220). The same pattern observed in audio---steering away from a structurally misaligned condition improves perceptual fidelity---transfers directly to the image domain without any architecture-specific modification.

\begin{table}[!htb]
\centering
\caption{\CSG transfer to DiffBIR (image restoration). \textbf{Bold}: better of Baseline / CSG per metric.}
\label{tab:diffbir}
\small
\setlength{\tabcolsep}{4pt}
\begin{tabular}{lccccc}
\toprule
\textbf{Method} & \textbf{PSNR$\uparrow$} & \textbf{SSIM$\uparrow$} & \textbf{LPIPS$\downarrow$} & \textbf{DISTS$\downarrow$} & \textbf{NIQE$\downarrow$}\\
\midrule
\multicolumn{6}{c}{\textit{RealSR-Val}} \\
\midrule
DiffBIR & 21.489 & 0.5840 & 0.3681 & 0.2431 & 6.317 \\
\quad + CSG & \textbf{21.490} & \textbf{0.6104} & \textbf{0.3398} & \textbf{0.2324} & \textbf{6.155} \\
\midrule
\multicolumn{6}{c}{\textit{DRealSR-Val}} \\
\midrule
DiffBIR & \textbf{23.410} & 0.5601 & 0.4761 & 0.2781 & 7.863 \\
\quad + CSG & 23.220 & \textbf{0.5832} & \textbf{0.4455} & \textbf{0.2682} & \textbf{7.594} \\
\midrule
\multicolumn{6}{c}{\textit{DIV2K-Val}} \\
\midrule
DiffBIR & 20.822 & 0.4960 & 0.3411 & 0.2136 & 5.680 \\
\quad + CSG & \textbf{21.015} & \textbf{0.5197} & \textbf{0.3275} & \textbf{0.2083} & \textbf{5.351} \\
\bottomrule
\end{tabular}
\end{table}

\subsection{Model scale: 200M vs.\ 500M}

Table~\ref{tab:model_scale} compares 200M and 500M at matched training steps without guidance. The larger model consistently improves music fidelity (LSD, SSIM) while matching speech perceptual quality.

\begin{table}[!htb]
\centering
\caption{200M vs.\ 500M at matched training steps (unguided). 500M improves music fidelity (LSD, SSIM) at every checkpoint while matching speech perceptual quality; 200M's higher NISQA comes at the cost of music LSD instability.}
\label{tab:model_scale}
\small
\setlength{\tabcolsep}{4pt}
\renewcommand{\arraystretch}{0.95}
\begin{tabular}{llcccc}
\toprule
\textbf{Scale} & \textbf{Arm} & \textbf{NISQA$\uparrow$} & \textbf{SBS$\uparrow$} & \textbf{LSD$\downarrow$} & \textbf{SSIM$\uparrow$} \\
\midrule
200M & Headroom-1k & 4.532 & 0.790 & 7.150 & 0.678 \\
500M & Headroom-1k & 4.363 & 0.789 & \textbf{7.032} & \textbf{0.679} \\
\midrule
200M & Headroom-2k & \textbf{4.581} & 0.788 & 8.722 & 0.651 \\
500M & Headroom-2k & 4.380 & \textbf{0.791} & \textbf{7.374} & \textbf{0.687} \\
\midrule
200M & Headroom-3k & \textbf{4.580} & 0.788 & 8.017 & 0.663 \\
500M & Headroom-3k & 4.421 & \textbf{0.794} & \textbf{7.639} & \textbf{0.694} \\
\midrule
200M & Fully-RL-1k & 4.496 & 0.792 & 9.104 & 0.663 \\
500M & Fully-RL-1k & 4.453 & \textbf{0.798} & \textbf{6.987} & \textbf{0.690} \\
\midrule
200M & Fully-RL-2k & \textbf{4.556} & 0.795 & 8.899 & 0.686 \\
500M & Fully-RL-2k & 4.488 & \textbf{0.802} & \textbf{7.424} & \textbf{0.692} \\
\midrule
200M & Fully-RL-3k & \textbf{4.647} & 0.798 & 8.895 & 0.670 \\
500M & Fully-RL-3k & 4.476 & \textbf{0.805} & \textbf{8.501} & \textbf{0.678} \\
\bottomrule
\end{tabular}
\end{table}

\subsection{Prompt-conditioned enhancement}

\tool can take an optional clean reference clip as an in-context prompt, placed before the target frames. We test it with the deployed Headroom-1k checkpoint and \CSG settings. On LibriVox (Table~\ref{tab:prompt_speech}), a 3\,s clip of the same speaker raises NISQA by a further 0.155 over \CSG alone (4.589 to 4.744) and mainly improves speaker identity, with SIM rising from 0.941 to 0.953. On MUSDB18 full songs (Table~\ref{tab:prompt_music}), the prompt is the first 3\,s of the clean version of the same clip, so this setting is an upper bound; it lowers FAD from 0.198 to 0.066 and raises PQ, CE, and CU by 0.33, 0.78, and 0.39, at a small LSD cost (6.958 to 7.147). The FAD and aesthetics values in Table~\ref{tab:prompt_music} come from a separate evaluation run, so we compare them only within the table.

\begin{table}[!htb]
\centering
\caption{Speaker-prompted result on LibriVox-GSR. \textbf{Bold}: best per column.}
\label{tab:prompt_speech}
\small
\setlength{\tabcolsep}{5pt}
\renewcommand{\arraystretch}{0.95}
\begin{tabular}{lcccccc}
\toprule
\textbf{Configuration} & \textbf{SIG$\uparrow$} & \textbf{BAK$\uparrow$} & \textbf{OVRL$\uparrow$} & \textbf{NISQA$\uparrow$} & \textbf{SBS$\uparrow$} & \textbf{SIM$\uparrow$} \\
\midrule
Base (no guidance)              & 3.593 & 4.162 & 3.338 & 4.364 & 0.789 & 0.934 \\
$+$ \CSG $\omega=1.0$          & 3.594 & \textbf{4.169} & 3.352 & 4.589 & 0.800 & 0.941 \\
$+$ \CSG $\omega=1.0$ + prompt & \textbf{3.646} & \textbf{4.169} & \textbf{3.415} & \textbf{4.744} & \textbf{0.808} & \textbf{0.953} \\
\bottomrule
\end{tabular}
\end{table}

\begin{table}[!htb]
\centering
\caption{Music-prompted result on MUSDB18 full songs. \textbf{Bold}: best per column.}
\label{tab:prompt_music}
\small
\setlength{\tabcolsep}{5pt}
\renewcommand{\arraystretch}{0.95}
\begin{tabular}{lcccccc}
\toprule
\textbf{Configuration} & \textbf{FAD$\downarrow$} & \textbf{LSD$\downarrow$} & \textbf{SSIM$\uparrow$} & \textbf{PQ$\uparrow$} & \textbf{CE$\uparrow$} & \textbf{CU$\uparrow$} \\
\midrule
Base (no guidance)              & 0.205 & 7.032 & 0.679 & 7.031 & 6.115 & 6.775 \\
$+$ \CSG $\omega=0.5$          & 0.198 & \textbf{6.958} & 0.682 & 7.198 & 6.293 & 6.911 \\
$+$ \CSG $\omega=0.5$ + prompt & \textbf{0.066} & 7.147 & \textbf{0.690} & \textbf{7.528} & \textbf{7.074} & \textbf{7.303} \\
\bottomrule
\end{tabular}
\end{table}

\end{document}